\documentclass[a4paper,11pt]{article}
\usepackage[T1]{fontenc}
\usepackage{jheppub} 
\usepackage{changepage}%
\usepackage{enumitem} %
\usepackage{lineno}
\usepackage{booktabs} 

\title{\boldmath Chiral higher-spin holography in flat space: representations beyond the singleton}

\author[a]{Songsong Pan}
\author[a,b]{and Dmitry Ponomarev}

\affiliation[a]{Institute for Theoretical and Mathematical Physics,\\
Lomonosov Moscow State University,
Lomonosovsky Avenue, Moscow, 119991, Russia}

\affiliation[b]{I.E. Tamm Theory Department,
Lebedev Physical Institute,\\
Leninsky Avenue, Moscow, 119991, Russia}

\emailAdd{span@itmp.msu.ru}
\emailAdd{ponomarev@lpi.ru}

\abstract{
We study representations of the deformed chiral Poincaré algebra, the symmetry algebra underlying chiral higher-spin holography.
Since this algebra admits no non-trivial central extensions, we may restrict our analysis to ordinary representations.
We start by classifying unitary irreducible representations of its maximal nilpotent ideal using the orbit method and then provide their explicit realisations.
 Next, we focus on a specific class of these representations that includes the chiral flat-space singleton representation as a particular case.
 Employing the method of induced representations, we then construct all associated unitary irreducible representations of the deformed chiral Poincaré algebra.}

\begin{document}
\maketitle
\flushbottom

\section{Introduction}

The AdS/CFT correspondence \cite{Maldacena:1997re,Witten:1998qj,Gubser:1998bc} relates quantum gravity theories in asymptotically anti-de Sitter spaces to conformal field theories on their boundaries. It improves our understanding of quantum gravity by providing its nonperturbative definition in terms of an independently defined dual non-gravitational quantum field theory. Moreover, for typical dual pairs this duality is of the strong-weak type, which allows one to study the strongly coupled regimes of quantum field theories via more accessible perturbative computations.

The success of the AdS/CFT correspondence has stimulated work on various extensions and generalisations of this construction. One such natural extension is a holographic duality that would involve Minkowski space as the bulk. In recent years, two approaches to flat-space holography, known as celestial and Carrollian holography, have been developed. The relation between them is discussed in \cite{Donnay:2022aba,Bagchi:2022emh,Mason:2023mti}. Although many interesting results have been obtained in this direction, most of the work has focused on defining and studying boundary theories by reconstructing them from their Minkowski-space duals. At the same time, explicit examples of independently defined dual pairs remain scarce. As notable exceptions, we mention the proposals in \cite{Costello:2022jpg,Stieberger:2022zyk,Costello:2023hmi,Stieberger:2023fju,Melton:2024akx,Bittleston:2024efo,Lipstein:2025jfj,Opreij:2026bdx}, which, however, all rely on special settings. Constructing an independently defined celestial or Carrollian theory that captures the full quantum dynamics of four-dimensional asymptotically flat gravity remains an open problem. Reviews of celestial and Carrollian holography as well as discussions of related aspects can be found in \cite{Strominger:2017zoo,Raclariu:2021zjz,Pasterski:2021rjz,Donnay:2023mrd,Nguyen:2025zhg,Ruzziconi:2026bix,Zhu:2026ofh}.

An alternative approach to flat-space holography, supplemented with an explicit dual pair, was put forward in \cite{Ponomarev:2022ryp,Ponomarev:2022qkx}.
It results from the application of the standard machinery developed for higher-spin holography in anti-de Sitter space \cite{Sezgin:2002rt,Klebanov:2002ja}\footnote{Some important elements of the construction of higher-spin holography in anti-de Sitter space can be found in earlier work \cite{Flato:1980zk}.} to the chiral higher-spin algebra \cite{Sharapov:2022faa,Ponomarev:2022atv}, the global symmetry algebra of the chiral higher-spin theory \cite{Metsaev:1991mt,Ponomarev:2016lrm}.
The key feature of higher-spin holography is that it is a weak-weak duality. In fact, in its simplest setups the boundary theory is free.
Free theories are known to have infinite-dimensional symmetry algebras \cite{Eastwood:2002su}, which simultaneously play the role of global symmetry algebras of higher-spin theories in the bulk \cite{Fradkin:1986ka}. It is the presence of these infinite-dimensional symmetries that makes higher-spin holography so special. These symmetries appear to be so constraining that they fix both the bulk and the boundary theories almost uniquely. Moreover, the fact that the boundary theory can be chosen to be free allows one to replace an analysis of the full quantum field dynamics with a much simpler representation-theoretic analysis.

Chiral higher-spin theories are interacting massless higher-spin theories in four-di\-men\-sional Minkowski space. These were proposed in \cite{Ponomarev:2016lrm}, where it was noted that by relaxing parity invariance in the earlier analysis of higher-spin interactions in light-cone gauge \cite{Metsaev:1991mt}, one can construct a consistent theory with cubic vertices only.
The chiral higher-spin theory is of self-dual type \cite{Ponomarev:2017nrr,Krasnov:2021nsq} and thus has the standard properties of such theories, including integrability.
At the same time, the Lagrangians of self-dual theories in Lorentzian signature are complex, which leads to problems with unitarity. Constructing a parity-invariant completion of chiral higher-spin theories therefore remains an important open problem. For recent work on chiral higher-spin theories and related developments, see \cite{Skvortsov:2018jea,Sharapov:2022wpz,Didenko:2022qga,Adamo:2022lah,Basile:2022mif,Neiman:2024vit,Basile:2024raj,Ponomarev:2024jyg,Mason:2025pbz,Serrani:2025owx,Kozaki:2026rdc,Boulanger:2026wle}.

The existence of the chiral higher-spin theory naturally entails the associated flat-space holographic construction.
A straightforward extension of higher-spin holography from anti-de Sitter space to flat space suggests regarding the chiral higher-spin algebra
\cite{Sharapov:2022faa,Ponomarev:2022atv} as a symmetry algebra of a free dual theory. This dual theory, the chiral flat-space singleton, can then be found \cite{Ponomarev:2022ryp} by following the standard construction \cite{Eastwood:2002su}. The Flato-Fronsdal theorem \cite{Flato:1978qz} was then generalised to flat space in \cite{Ponomarev:2022qkx}, where it was shown that
operators bilinear in singletons realise the one-particle states of a tower of massless higher-spin fields in the four-dimensional Minkowski bulk space.
Furthermore, the two- and three-point correlators of these operators, computed via Wick's theorem, were shown to agree with the two- and three-point amplitudes in the chiral higher-spin theory \cite{Ponomarev:2022qkx}.

Turning to higher-point correlators, we find that Wick's theorem gives a non-vanishing result. As pointed out in \cite{Ponomarev:2022qkx}, this seems to be in tension with the bulk computation, as higher-point amplitudes in self-dual theories were believed to vanish.
Though suitable higher-spin amplitudes were already known purely from symmetry considerations \cite{Ponomarev:2022atv}, it was not clear how these amplitudes were connected to the action of the chiral higher-spin theory.
The resolution of this puzzle was prompted by recent work \cite{Guevara:2026qzd}, in which it was found that once the $i\varepsilon$ prescription is treated properly, higher-point amplitudes in self-dual Yang-Mills theory are in fact non-trivial.
This stimulated further work \cite{Serrani:2026azw}, in which the computation of amplitudes in chiral higher-spin theories was revisited to account for previously neglected $i\varepsilon$ contributions.

A distinguishing feature of chiral higher-spin holography is that singletons form representations of the so-called deformed chiral Poincaré algebra rather than the usual Poincaré algebra.
The deformed chiral Poincaré algebra can be regarded as a version of the Maxwell algebra in which the generators associated with the field strength are self-dual.
In particular, the translations of the deformed chiral Poincaré algebra do not commute, but instead have the same commutator as $U(1)$-covariantised momenta in a constant self-dual electromagnetic field.
Unlike singletons, the higher-spin fields built from the singleton constituents according to the flat-space Flato-Fronsdal theorem transform in representations in which translations do commute. Therefore, these composite higher-spin fields can be realised as ordinary massless fields propagating in empty Minkowski space. No deformations of the background are needed, or at least the higher-spin fields do not couple to them.

In summary, chiral higher-spin holography provides an example of a holographic duality with Minkowski space as the bulk space and two dual theories defined independently. This duality was checked at the level of two- and three-point functions, while the matching of higher-point functions is to a large extent controlled by higher-spin symmetries.
Though the appearance of Maxwell-like symmetries in this context may seem unusual, we believe that the connection with celestial and Carrollian holography may, in principle, be established. In this regard, we would like to mention that chiral higher-spin theories were also studied within the celestial framework, and it was found that they lead to an associative celestial OPE
 \cite{Ren:2022sws,Monteiro:2022xwq,Serrani:2025oaw}.
 Besides that, in \cite{Campoleoni:2021blr,Bekaert:2022ipg,Bekaert:2022oeh,Bekaert:2024itn} other candidate flat-space higher-spin algebras and the associated holographic duals were discussed in the Carrollian setting. Finally, in \cite{Ponomarev:2026azo} a new type of higher-spin algebra featuring a supertranslation sector was found.

An important ingredient is still missing from chiral higher-spin holography. Thus far, chiral flat-space singletons have been defined in the language of representation theory, while a
suitable spacetime that would support the singleton representation as a local field theory remains unknown.
In order to find such a local field-theoretic description, one may try to realise the singleton representation directly on the null boundary of Minkowski space, the natural choice most often discussed in the literature.
In this case, the boundary would be supplemented with additional structures to account for non-commuting translations.
Alternatively, we may first realise representations of the deformed chiral Poincaré algebra as bulk fields,
identify the relevant background structures,
 and then explore various manifolds that can encode the necessary Cauchy data and support the dual descriptions.

In the present paper we will take the first steps towards the implementation of the second approach. Firstly, it seems that this approach is more systematic, as it allows us to derive rather than guess the space that will accommodate the dual theory. Secondly, by starting on the bulk side, we can rely on the intuition and the results of earlier work relating representations of various versions of the Maxwell group to field theories in constant electromagnetic backgrounds \cite{Bacry:1970du,Schrader:1972zd}\footnote{See also \cite{Beckers:1983gp,Negro1990Relativistic,Fedoruk:2012ka,Gomis:2017cmt} for further work on the Maxwell algebra and its representations.}.
As we will see, this connection is not as straightforward as the familiar connection between representations of the Poincaré group and fields propagating in flat space \cite{Wigner:1939cj}. Similar difficulties are expected for representations of the deformed chiral Poincaré algebra, so we will clarify them first and then address the boundary description separately. In order to do that, it is convenient to deal with a family of representations, rather than with the chiral flat-space singleton representation itself, as the latter may have too few degrees of freedom to be identified with a bulk field. Moreover, we expect that chiral higher-spin holography is just an example of a more general holographic setup that features other holographically dual pairs. Thus, understanding the representation theory of the deformed chiral Poincaré algebra beyond singletons can be useful for future extensions.

More specifically, in the present paper we will study unitary irreducible representations of the deformed chiral Poincaré algebra in Klein signature. 
Since this algebra admits no non-trivial central extensions, we may restrict our analysis to ordinary representations.
A Lie group $\mathcal K$ obtained by exponentiation of the deformed chiral Poincaré algebra has a normal nilpotent subgroup $\mathcal N$, so the unitary irreducible representations of the full group can be studied systematically. Namely, the unitary irreducible representations of the nilpotent normal subgroup can be classified and explicitly constructed using the orbit method \cite{Kirillov_1962}. Then the unitary irreducible representations of the entire group $\mathcal K$ can be systematically analysed using the method of induced representations \cite{Mackey1958Extensions}.
Below, we will classify and explicitly construct all unitary irreducible representations of $\mathcal N$. Then, focusing on a class of its coadjoint orbits that includes the orbit of the chiral singleton representation, we will construct the associated unitary irreducible representations of $\mathcal K$. In our analysis, we will at times depart from the schemes proposed in
\cite{Kirillov_1962} and \cite{Mackey1958Extensions}, replacing them with more familiar field-theoretic constructions. We will nevertheless rely on these systematic approaches to
argue for the completeness of our classification in the sector considered. Moreover, we will be interested in representations of the deformed chiral Poincaré Lie algebra, so although various groups will appear at intermediate stages of our discussion, we will ignore the related topological issues.

This paper is organised as follows. In section \ref{sec:maxwell-review} we briefly review the representation theory associated with fields propagating in constant electromagnetic backgrounds. Next, in section \ref{sec:singalg} we discuss chiral higher-spin holography, focusing on its algebraic side and drawing connections with the previous section. In section \ref{sec:prog} we summarise the program that needs to be implemented in order to classify unitary irreducible representations of the deformed chiral Poincaré algebra.
 Then, in section \ref{nullorbitsx1} we implement the first step of this program. Namely, we classify and explicitly construct all unitary irreducible representations of $\mathbb{X}$, the Lie algebra of the nilpotent normal subgroup $\mathcal N$. We then focus on a particular class of these representations, which itself splits into two different cases.
 Unitary irreducible representations of the deformed chiral Poincaré algebra associated with the first case are constructed in section \ref{sec:6}, while the second case is covered in section \ref{sec:7}.
 Finally, we conclude in section \ref{sec:8}. Our conventions and some technical results are collected in the appendices.

\section{Maxwell algebras and field theories} \label{sec:maxwell-review}

In the following sections we will discuss representations of the deformed chiral Poincaré algebra, which is closely related to the Maxwell algebra. The latter algebra and the associated representation theory were previously studied in the context of the symmetries of the equations of motion of free fields propagating in constant electromagnetic backgrounds \cite{Bacry:1970du,Schrader:1972zd,Beckers:1983gp}. In the present section we will briefly review these results.
In doing so, we would like to emphasise that the connection between the representations of the Maxwell algebra and the aforementioned field equations is much less straightforward than
in more familiar settings, such as theories in Minkowski space, where consistent free field equations are directly connected to unitary irreducible representations of the Poincaré algebra \cite{Wigner:1939cj}. Moreover, depending on the perspective, different authors attribute different symmetries to the problem in question. In particular, one may regard certain subalgebras of the Maxwell algebra, rather than the Maxwell algebra itself, as symmetry algebras of the problem. Similarly, when discussing chiral higher-spin holography, we will encounter different perspectives, which result in different symmetry algebras.

The Klein-Gordon equation in an electromagnetic background reads
\begin{equation}
\label{26oct1}
\bigl[D^2-m^2\bigr]\phi(x)=0,
\end{equation}
where 
\begin{equation}
\label{260ct1x1}
D_\mu \equiv \partial_\mu-iq A_\mu(x) 
\end{equation}
 is the standard covariant derivative, $m$ is the mass and $q$ is the electric charge. We will refer to the electromagnetic background as constant if the associated field strength is constant,
\begin{equation}
\label{26oct2}
\partial_\rho f_{\mu\nu}(x)=0,\qquad   f_{\mu\nu}(x)\equiv \partial_{\nu}A_\mu(x)-\partial_\mu A_\nu(x).
\end{equation}
It is convenient to choose the gauge
\begin{equation}
\label{26oct3}
A_\mu(x) = -\frac{1}{2}x^\nu f_{\nu\mu}. 
\end{equation}
Then the wave operator in (\ref{26oct1}) can be expressed in terms of the constant field strength $f_{\mu\nu}$.

The fact that (\ref{26oct1}) depends explicitly on $x$ through (\ref{26oct3}) entails that this equation is not invariant under translations\footnote{In this section and the next (section \ref{sec:singalg}), we adopt the standard abuse of notation by using the same symbol for Lie algebra generators and their corresponding representation operators. In subsequent sections, to avoid confusion, we distinguish them in our notation.}
\begin{equation}
\label{26oct4}
P_\mu \equiv - i \partial_\mu.
\end{equation}
One can, however, consider deformed (covariantised) translations 
\begin{equation}
\label{26oct5}
\Pi_\mu \equiv - i \partial_\mu+ qA_\mu,
\end{equation}
which commute with the covariant derivatives,
\begin{equation}
\label{26oct6}
[D_\mu,\Pi_{\nu}]=0,
\end{equation}
thus leaving (\ref{26oct1}) invariant. The commutator of the deformed translations gives
\begin{equation}
\label{26oct7}
[\Pi_\mu,\Pi_\nu] = iqf_{\mu\nu}.
\end{equation}
This means that solutions of (\ref{26oct1}) realise a representation of an algebra that, unlike the Poincaré algebra, involves deformed, non-commuting translations.

Proceeding further, one encounters a difficulty that is related to the fact that (\ref{26oct1}) is covariant rather than invariant with respect to Lorentz transformations.
To be more precise, under Lorentz transformations the field strength transforms non-trivially,
\begin{equation}
\label{26oct7x1}
\delta_{J_{\mu\nu}} f_{\rho\sigma}=-i\left(\eta_{\nu\rho}f_{\mu\sigma}-\eta_{\mu\rho}f_{\nu\sigma}+\eta_{\nu\sigma}f_{\rho\mu}-\eta_{\mu\sigma}f_{\rho\nu}\right)
\end{equation}
and solutions of (\ref{26oct1}) are mapped to solutions of the same equation only if the field strength $f_{\mu\nu}$ is adjusted accordingly.
In contrast to the case just discussed, free field theories in Minkowski space involve only the background Minkowski metric, which is invariant under the action of the Poincaré algebra. Solutions of the respective equations of motion are thus mapped to solutions without any adjustment to the equations.

In representation theory there are two different approaches to dealing with the non-trivial transformations of the background in (\ref{26oct7x1}).
One option is to regard the space of solutions of (\ref{26oct1}) as a representation of the algebra that includes only those Lorentz transformations that leave a chosen field strength invariant. Alternatively, one can consider a larger covariance algebra that includes all Lorentz transformations. This, however, comes at a cost. The associated representation space is no longer spanned by the solutions of (\ref{26oct1}) with a fixed field strength. Instead, it is spanned by the union of the solution spaces of (\ref{26oct1}) with field strengths belonging
 to the Lorentz group orbits generated by (\ref{26oct7x1}).

The first approach was advocated in \cite{Bacry:1970du}. For a non-vanishing field strength $f$, it is not hard to see that its stability subgroup in the Lorentz group is generated by
\begin{equation}
\label{27oct1}
I\equiv -\frac{1}{2}f^{\mu\nu}J_{\mu\nu},\quad I^*\equiv -\frac{1}{2}f^{*\mu\nu} J_{\mu\nu},
\end{equation}
where
\begin{equation}
\label{27oct2}
 f^{*\mu\nu}\equiv \frac{1}{2}\epsilon^{\mu\nu\rho\tau}f_{\rho\tau}.
 \end{equation}
 Moreover, it is easily checked that this subgroup is Abelian.
 Summarising all the commutation relations, we find the following symmetry algebra $\mathbb{M}_p$ of (\ref{26oct1}),
\begin{equation}
\label{27oct3}
\begin{split}
&[\Pi_\mu,\Pi_\nu]=iQf_{\mu\nu},\\
&[I,\Pi_\mu]=-if_{\mu\nu}\Pi^\nu,\quad [I^*,\Pi_\mu]=-if^*_{\mu\nu}\Pi^\nu,\quad
[I,I^*]=0,\\
&[Q,\Pi_\mu]=0, \quad [Q,I]=0, \quad [Q,I^*]=0,
\end{split}
\end{equation}
which was referred to as the physical kinematical algebra in \cite{Bacry:1970du}.
In these commutation relations, the components $f_{\mu\nu}$ are understood as a set of parameters, while the charge $q$ in (\ref{26oct7}) was promoted to a central Lie algebra element $Q$.
Note also that although the commutation relations (\ref{27oct3}) have the same form for all $f_{\mu\nu}$, these relations define non-isomorphic Lie algebras for different classes of field strengths. Nevertheless, the respective Casimir operators can be written uniformly and, moreover, in a Lorentz-invariant form
\begin{equation}\label{27oct4}
C_1=Q, \quad C_2=\Pi^{\mu}\Pi_\mu-2QI,\quad C_3=r^2- \frac{1}{2}f^{\mu\nu}f^{*}_{\mu\nu}QI^*,
\end{equation}
where
\begin{equation}\label{27oct5}
r^{\mu}\equiv \Pi_{\nu}f^{*\nu\mu}.
\end{equation}

Alternatively, if one insists on retaining the full Lorentz algebra \cite{Schrader:1972zd}, the field strength should be promoted to a set of Lie algebra generators in order to implement its non-trivial transformations in (\ref{26oct7x1}). The electric charge in (\ref{26oct7}) should then be interpreted as a parameter. This leads to the Maxwell algebra $\mathbb{M}$,
\begin{equation}
\label{27oct6}
\begin{split}
&[\Pi_\mu,\Pi_\nu]=iqF_{\mu\nu},\quad [\Pi_\mu,F_{\rho\sigma}]=0, \quad  \quad [F_{\mu\nu},F_{\rho\sigma}]=0,\\
&[J_{\mu\nu},F_{\rho\sigma}]=-i\left(\eta_{\nu\rho}F_{\mu\sigma}
-\eta_{\mu\rho}F_{\nu\sigma}+\eta_{\nu\sigma}F_{\rho\mu}
-\eta_{\mu\sigma}F_{\rho\nu}\right),\\
& [J_{\mu\nu},J_{\rho\sigma}]=-i\left(\eta_{\nu\rho}J_{\mu\sigma}-\eta_{\mu\rho}J_{\nu\sigma}+\eta_{\mu\sigma}J_{\nu\rho}
-\eta_{\nu\sigma}J_{\mu\rho}\right),\\
&[J_{\mu\nu},\Pi_\rho]=-i\left(\eta_{\nu\rho}\Pi_\mu-\eta_{\mu\rho}\Pi_\nu
\right).
\end{split}
\end{equation}
The fact that the field strength was promoted to a set of Lie algebra generators $F$ entails that the associated representations will be given by wave functions
on spaces extended by additional coordinates $f_{\mu\nu}$,
\begin{equation}
\label{27oct7}
\phi(x)\to \phi(x,f),
\end{equation}
which give the eigenvalues of the generators $F$,
\begin{equation}
\label{27oct8}
 F_{\mu\nu}\phi(x,f)=f_{\mu\nu}\phi(x,f).   
\end{equation}
In particular, the Maxwell algebra is the symmetry algebra of the Klein-Gordon equation extended to field-strength space,
\begin{equation}
\label{27oct9}
\bigl[D^2-m^2\bigr]\phi(x,f)=0,
\end{equation}
rather than of the Klein-Gordon equation (\ref{26oct1}) itself.

Despite the differences between the two approaches, the associated representation theories are closely related. In particular, the Casimir operators of the Maxwell algebra (\ref{27oct6})
are
\begin{equation}
\label{27oct10}
\begin{split}
& \tilde{C}_2=\Pi^{\mu}\Pi_\mu-2q\tilde{I},\quad \tilde{C}_3=\tilde{r}^2- \frac{1}{2}F^{\mu\nu}F^{*}_{\mu\nu}q\tilde{I}^*,\\
 & C_4=F^{\mu\nu}F_{\mu\nu},\quad C_5=F^{\mu\nu}F^{*}_{\mu\nu},
 \end{split}
\end{equation}
where 
\begin{equation}
\label{27oct11}
\tilde{I}\equiv -\frac{1}{2}F^{\mu\nu}J_{\mu\nu},\quad \tilde{I}^*\equiv -\frac{1}{2}F^{*\mu\nu} J_{\mu\nu},
\quad \tilde{r}^{\mu}\equiv \Pi_{\nu}F^{*\nu\mu}.
\end{equation}
In (\ref{27oct10}), $\tilde{C}_2$ and $\tilde{C}_3$ are the counterparts of the Casimir operators $C_2$ and $C_3$ in (\ref{27oct4}). The only difference is that the components of $f$, rather than $q$, are treated as Lie algebra generators. In addition to that, (\ref{27oct10}) contains the Casimir operators $C_4$ and $C_5$, which for generic field strengths specify the Lorentz group orbits of $f$ in field-strength space.
These operators were absent in the previous approach as the field strength was held fixed and the Lorentz group was broken down to the associated stability subgroup.
Moreover, if $q$ is treated as a parameter in (\ref{27oct3}), these algebras can be regarded as the subalgebras of the Maxwell algebra that stabilise a fixed field strength\footnote{Strictly speaking, one should also take the quotient of each such subalgebra by the field strength generators that are represented trivially.}.
Representations of the full Maxwell algebra can then be induced from representations of these subalgebras, thus establishing the equivalence of the two approaches.

Besides the issue mentioned above concerning the non-trivial transformations of the field strength under the Lorentz group, there is another unusual feature of the representation theory of the algebras (\ref{27oct3}) and (\ref{27oct6}). This feature concerns the relation between these representations and the familiar field equations. Namely, the standard lore, which is largely based on \cite{Wigner:1939cj}, is that consistent free field theories are in one-to-one correspondence with the unitary irreducible representations of their symmetry groups. In this context, the labels that distinguish inequivalent unitary irreducible representations are interpreted as charges, such as spin and mass, that distinguish particle species. This lore largely fails for free field theories in a constant electromagnetic background and for representations of (\ref{27oct3}) or (\ref{27oct6}).

Indeed, from a field-theoretic perspective, one can anticipate that the relevant charges characterising a particle in an electromagnetic background are its mass, its spin and its $U(1)$ charge. Focusing for definiteness on the approach based on the physical kinematical algebra (\ref{27oct3}), one can see that the $U(1)$ charge is indeed one of its Casimir operators (\ref{27oct4}). By a straightforward computation one can show that $C_2$ in the representation (\ref{26oct5}) reproduces the mass squared up to a sign,
\begin{equation}
\label{27oct12}
C_2 \phi(x) = -D^2\phi(x) = -m^2\phi(x).
\end{equation}
At the same time, the Klein-Gordon equation (\ref{26oct1}), which describes a massive charged scalar field, does not even define an irreducible representation of (\ref{27oct3}).
In order for (\ref{26oct1}) to define an irreducible representation of (\ref{27oct3}), one also has to fix the value of the Casimir operator $C_3$, which does not specify the particle species but rather characterises the particle's motion. In particular, for $f_{12}=B\ne0$ with all other components vanishing, the spectrum of $C_3$ on positive-energy solutions of the Klein-Gordon equation is given by \cite{Schrader:1972zd}
\begin{equation}
\label{8dec1}
C_3= B^2\big(m^2+(2n+1)|qB|)\big), \qquad n=0,1,\dots,
\end{equation}
where $n$ labels the Landau levels.
Finally, with the field-theoretic roles of all the Casimir operators of $\mathbb{M}_p$ clarified, we find, rather counterintuitively, that it lacks a Casimir operator corresponding to spin.


\section{Maxwell algebras in chiral higher-spin holography}
\label{sec:singalg}

In this section we briefly review some representation-theoretic aspects of chiral higher-spin holography in flat space \cite{Ponomarev:2022ryp,Ponomarev:2022qkx}.
In this context it is more convenient to use Lorentz spinors instead of vectors. Moreover, in the present section we will assume that dotted and undotted spinors are complex and independent. Our conventions for $sl(2,\mathbb{C})$ spinors and some useful formulas from the vector-spinor dictionary are collected in Appendix \ref{A}.

The chiral flat-space singleton representations were originally defined in \cite{Ponomarev:2022ryp} as representations of the following algebra 
$\mathbb{K}$
\begin{equation}
\label{28oct1}
[\bar J_{\dot\alpha\dot\alpha},\bar J_{\dot\beta\dot\beta}]=-4i\,\epsilon_{\dot\alpha\dot\beta}\bar J_{\dot\alpha\dot\beta},\quad [\Pi_{\alpha\dot\alpha},\bar J_{\dot\beta\dot\beta}]=-2i\,\epsilon_{\dot\alpha\dot\beta}\Pi_{\alpha\dot\beta},\quad [\Pi_{\alpha\dot\alpha},\Pi_{\beta\dot\beta}]=i\epsilon_{\dot\alpha\dot\beta}F_{\alpha\beta},
\end{equation}
where
 $F$ denotes a set of central Lie algebra generators. This algebra emerges naturally from the application of the universal enveloping algebra approach \cite{Eastwood:2002su} to the global chiral higher-spin algebra \cite{Sharapov:2022faa,Ponomarev:2022atv}. It can also be obtained \cite{Ponomarev:2022atv} as a result of the generalised İnönü-Wigner contraction \cite{Inonu:1953sp} of $so(3,2)$.
 The chiral singleton representations are realised on functions $c_\lambda(a)$ of a single variable $a$ via the following set of differential operators
\begin{equation}\label{28oct2}
\begin{aligned}
&\bar J_{\dot 1\dot 1}=-a^2,
\qquad \bar J_{\dot 2\dot 2}=\frac{\partial^2}{\partial a^2},
\qquad \bar J_{\dot 1\dot 2}=-i\left(a\frac{\partial}{\partial a}+\frac12\right),\\
&\Pi_{\alpha\dot 1}=-\frac{1}{\sqrt2}\lambda_\alpha a, 
\qquad \Pi_{\alpha\dot 2}=-\frac{i}{\sqrt2}\lambda_\alpha
\frac{\partial}{\partial a}, \qquad F_{\alpha\alpha}=\frac12\lambda_\alpha\lambda_\alpha. 
\end{aligned}
\end{equation}
Here $\lambda$ is a fixed $sl(2,\mathbb{C})$ spinor parametrising a family of representations (\ref{28oct2}).

An important part of higher-spin holography in anti-de Sitter space is the Flato-Fronsdal theorem \cite{Flato:1978qz}, which says that the tensor product of two singleton representations of $so(3,2)$ decomposes into the direct sum of massless representations of all spins. In order to introduce its flat-space counterpart, we first define the master higher-spin representations of $\mathbb{K}$. These are realised on functions $\Phi(\lambda;\bar\lambda)$ of a single spinor $\bar\lambda$, while $\lambda$ parametrises the members of this family of representations. The action of $\mathbb{K}$ is realised as
\begin{equation}
\label{28oct3}
 \bar J_{\dot\alpha\dot\alpha}
=2i\bar\lambda_{\dot\alpha}
 \frac{\partial}{\partial\bar\lambda^{\dot\alpha}},
 \qquad
 \Pi_{\alpha\dot\alpha}=-\lambda_{\alpha}\bar\lambda_{\dot\alpha},
 \qquad F_{\alpha\alpha}=0.
\end{equation}
The flat-space Flato-Fronsdal theorem \cite{Ponomarev:2022qkx} states that the tensor product of two singleton representations (\ref{28oct2}) with parameters $\lambda$ and $i\lambda$ gives the master higher-spin representation (\ref{28oct3}) with parameter $\lambda$\footnote{Note that in this original formulation the parameters $\lambda$ and $i\lambda$ cannot both be real. As we will discuss below, by rearranging signs in (\ref{28oct2}) one can construct singleton representations with opposite values of $F$ while keeping all spinors real.}. This statement was established by providing an explicit invertible $\mathbb{K}$-equivariant map
\begin{equation}
\label{28oct4}
\begin{aligned}
C_{\lambda,i\lambda}
(a_1,a_2)=\int d\bar\lambda^{\dot1}\,d\bar\lambda^{\dot2}\,
\exp\left[-\frac{i}{\sqrt{2}}(a_1-ia_2)
\bar\lambda^{\dot1}\right]
\delta\left(\bar\lambda^{\dot2}+\frac1{\sqrt{2}}(a_1+ia_2)\right)
\Phi(\lambda;\bar\lambda)
\end{aligned}
\end{equation}
that intertwines the wave function $\Phi(\lambda;\bar\lambda)$ of the master higher-spin representation and the wave function $C_{\lambda,i\lambda}
(a_1,a_2)$ of the tensor product of singletons.

So far, higher-spin fields have been defined only as representations of $\mathbb{K}$. In order to make contact with the familiar representations of the Poincaré algebra, we consider
the following algebra $\mathbb{S}$
\begin{equation}
\label{28oct5}
\begin{split}
 [J_{\alpha\alpha},J_{\beta\beta}]&=-4i\,\epsilon_{\alpha\beta}J_{\alpha\beta},\quad
[\Pi_{\alpha\dot\alpha},J_{\beta\beta}]=-2i\,\epsilon_{\alpha\beta}\Pi_{\beta\dot\alpha},\quad[F_{\alpha\alpha},J_{\beta\beta}]=-4i\,\epsilon_{\alpha\beta}F_{\alpha\beta},\\
 [\bar J_{\dot\alpha\dot\alpha},\bar J_{\dot\beta\dot\beta}]&=-4i\,\epsilon_{\dot\alpha\dot\beta}\bar J_{\dot\alpha\dot\beta},\quad [\Pi_{\alpha\dot\alpha},\bar J_{\dot\beta\dot\beta}]=-2i\,\epsilon_{\dot\alpha\dot\beta}\Pi_{\alpha\dot\beta},\quad [\Pi_{\alpha\dot\alpha},\Pi_{\beta\dot\beta}]=i\epsilon_{\dot\alpha\dot\beta}F_{\alpha\beta}.
 \end{split}
\end{equation}
 It is an extension of $\mathbb{K}$ by the self-dual Lorentz generators $J_{\alpha\alpha}$.
The resulting algebra $\mathbb{S}$ is a quotient 
of the four-dimensional version of the Maxwell algebra (\ref{27oct6}) by the ideal generated by the anti-self-dual field strengths $\bar{F}$.
Both the singleton and higher-spin representations of $\mathbb{S}$ can be obtained from the respective representations (\ref{28oct2}) and (\ref{28oct3}) of $\mathbb{K}$ via the following simple covariantisation procedure. First,
$c_\lambda(a)$ and $\Phi(\lambda;\bar\lambda)$ need to be understood as wave functions that depend on $\lambda$ in addition to $a$ and $\bar\lambda$, respectively.
Then the self-dual Lorentz algebra generators act as
\begin{equation}
\label{28oct7}
J_{\alpha\alpha}
 =2i\lambda_{\alpha}\frac{\partial}{\partial\lambda^{\alpha}}.
\end{equation}
For the massless representations (\ref{28oct3}), the self-dual field strength generators act trivially. As a result, the deformed translations commute.
With (\ref{28oct3}) and (\ref{28oct7}),
we thus recover the familiar tower of positive-energy massless higher-spin representations of the Poincaré algebra.
Also note that the singleton representation of (\ref{28oct5}) constructed above is not irreducible. An irreducible representation also requires the choice of parity under $(\lambda,a)\to(-\lambda,-a)$. For further details we refer the reader to \cite{Ponomarev:2022ryp}.

It is worth emphasising that the left-hand side of (\ref{28oct4}) no longer represents a wave function of the tensor product of two singletons if these are understood as representations of
$\mathbb{S}$. Instead, it represents their tensor product projected onto the $F$-singlet sector.
Thus, as in the discussion in the previous section, there are two perspectives on the group-theoretic description of chiral higher-spin holography in flat space, each with its own advantages and drawbacks. The Flato-Fronsdal theorem is more naturally formulated in terms of representations of $\mathbb{K}$, while
the extension to $\mathbb{S}$ is needed if one wants to make contact with the familiar massless higher-spin fields. 

The comparison with the discussion in the previous section also suggests introducing two further Lie algebras. The first, denoted by $\mathbb{K}_p$, is defined by the following commutation relations
\begin{equation}
\label{29oct1}
[\bar J_{\dot\alpha\dot\alpha},\bar J_{\dot\beta\dot\beta}]=-4i\,\epsilon_{\dot\alpha\dot\beta}\bar J_{\dot\alpha\dot\beta},\quad [\Pi_{\alpha\dot\alpha},\bar J_{\dot\beta\dot\beta}]=-2i\,\epsilon_{\dot\alpha\dot\beta}\Pi_{\alpha\dot\beta},\quad [\Pi_{\alpha\dot\alpha},\Pi_{\beta\dot\beta}]=iQ\epsilon_{\dot\alpha\dot\beta}f_{\alpha\beta},
\end{equation}
where $Q$ is central. To arrive at (\ref{29oct1}) from (\ref{28oct1}), by analogy with (\ref{27oct3}), we introduced the $U(1)$ generator $Q$, while the components of $f_{\alpha\beta}$ are regarded as a set of parameters.
Reformulated in these terms, the Flato-Fronsdal theorem (\ref{28oct4}) involves two singletons with opposite $U(1)$ charges, and their tensor product gives the tower of higher-spin fields that are $U(1)$ singlets.
In this form, the Flato-Fronsdal theorem fits more naturally into the standard holographic dictionary, in which
the boundary theory enjoys an internal symmetry and the bulk fields correspond to boundary operators that are singlets under this symmetry \cite{Maldacena:1997re,Witten:1998qj,Gubser:1998bc,Sezgin:2002rt,Klebanov:2002ja}.

Finally, it seems natural to consider the direct counterparts of the physical kinematical algebras (\ref{27oct3}) with self-dual field strengths. 
For a self-dual field strength $f_{\alpha\alpha}$, part of its stability subgroup in the Lorentz group is generated by $\bar J_{\dot\alpha\dot\alpha}$.
In addition to that, the generator
\begin{equation}
\label{30oct1}
I^s\equiv f^{\alpha\alpha}J_{\alpha\alpha}
\end{equation}
belongs to the stabiliser of $f$. This leads to the algebra $\mathbb{S}_p$ with the following non-vanishing commutation relations
\begin{equation}
\label{30oct2}
\begin{split}
[\bar J_{\dot\alpha\dot\alpha},\bar J_{\dot\beta\dot\beta}]&=-4i\,\epsilon_{\dot\alpha\dot\beta}\bar J_{\dot\alpha\dot\beta},\qquad [\Pi_{\alpha\dot\alpha},\bar J_{\dot\beta\dot\beta}]=-2i\,\epsilon_{\dot\alpha\dot\beta}\Pi_{\alpha\dot\beta},\\
[\Pi_{\alpha\dot\alpha},\Pi_{\beta\dot\beta}]&=iQ\epsilon_{\dot\alpha\dot\beta}f_{\alpha\beta}, \qquad 
[I^s,\Pi_{\alpha\dot\alpha}]=2i\,f_{\alpha}{}^{\beta}\Pi_{\beta\dot\alpha}.
\end{split}
\end{equation}
Note that for the chiral flat-space singleton with self-dual Lorentz generators realised as in (\ref{28oct7}) and the components of $f$ understood as parameters, $I^s$ is represented trivially.

Above we mentioned a few related Lie algebras that can be relevant in the context of chiral higher-spin holography. Below we will classify those representations of
the deformed chiral Poincaré algebra
(\ref{28oct1}) for which the field strength is null and non-vanishing,
\begin{equation}
\label{31oct1}
f_{\alpha\alpha}f^{\alpha\alpha}=0, \qquad f\ne 0.
\end{equation}
The chiral singleton representation (\ref{28oct2}) is a representation of this type. We will thus construct a family of representations of which the chiral singleton is a particular member.
The associated representations of the other algebras mentioned above can be constructed in a straightforward manner. For example, representations of (\ref{28oct5}) can be induced via
(\ref{28oct7}). For brevity, below we will refer to field strengths satisfying (\ref{31oct1}) simply as null. We will also refer to them as rank-one field strengths, which is an alternative way of expressing (\ref{31oct1}).

Before proceeding to the actual classification, we would like to emphasise that it does not simply reduce to substituting self-dual field strengths into
the classifications of representations of (\ref{27oct3}) or (\ref{27oct6})
carried out in \cite{Bacry:1970du} and \cite{Schrader:1972zd}, respectively.
These results cannot be applied directly for two reasons.
Firstly, the analyses in \cite{Bacry:1970du} and \cite{Schrader:1972zd} do not cover the self-dual case, since both works deal with unitary representations.
Unitarity requires the field strength generators to take real values, a condition incompatible with self-duality in Lorentzian signature. Besides that, as we will now illustrate, self-dual field strengths form a special case that substantially changes the representation-theoretic analysis.

\begin{table}[htbp]
    \centering
    \caption{Variants of the Maxwell algebra and their Casimir operators}
    \vspace{0.3cm}
    \label{table1}
    
    \begin{tabular}{c c c c}
        \toprule
        \textbf{Lie algebra} & \textbf{Generators} & \textbf{Commutation} & \textbf{Casimir operators} \\
           & & \textbf{relations} & \\
        \midrule
       $\mathbb{M}_p$       & $\Pi_\mu, I,I^*,Q$  & (\ref{27oct3})      & $C_1=Q$ \\
                 &   &      & $C_2=\Pi^{\mu}\Pi_\mu-2QI$ \\
                         &   &      & $C_3=r^2- \frac{1}{2}f^{\mu\nu}f^{*}_{\mu\nu}QI^*$ \\
                           \midrule
           $\mathbb{M}$    & $\Pi_\mu, J_{\mu\nu}, F_{\mu\nu}$  & (\ref{27oct6})     & $\tilde{C}_2=\Pi^{\mu}\Pi_\mu-2q\tilde{I}$ \\
            &   &      & $\tilde{C}_3=\tilde{r}^2- \frac{1}{2}F^{\mu\nu}F^{*}_{\mu\nu}q\tilde{I}^*$ \\
            &   &      & $C_4=F^{\mu\nu}F_{\mu\nu}$ \\
            &   &      & $C_5=F^{\mu\nu}F^{*}_{\mu\nu}$ \\
               \midrule
        $\mathbb{K}$       & $\Pi_{\alpha\dot\alpha}, \bar{J}_{\dot\alpha\dot\alpha}, F_{\alpha\alpha}$  & (\ref{28oct1})      & 
        $C_{7|\alpha\alpha}=F_{\alpha\alpha}$
         \\
    &   &      & $C_6=
 \frac{1}{4}F^2\bar J^2
 +\frac14(\Pi^2)^2$ \\
 &   &      &  $+F^{\alpha\beta}
 \Pi_{\alpha\dot\alpha}\Pi_{\beta\dot\beta}
 \bar J^{\dot\alpha\dot\beta}$  \\
    \midrule
          $\mathbb{S}$       & $\Pi_{\alpha\dot\alpha}, \bar{J}_{\dot\alpha\dot\alpha}, J_{\alpha\alpha},F_{\alpha\alpha}$  & (\ref{28oct5})      & $C_4'=F_{\alpha\alpha}F^{\alpha\alpha}$  \\
            &   &      & $\tilde{C}'_2=\Pi^{\alpha\dot\alpha}\Pi_{\alpha\dot\alpha} - F^{\alpha\alpha}J_{\alpha\alpha}$ \\
                  &   &       & $C_6=
 \frac{1}{4}F^2\bar J^2
 +\frac14(\Pi^2)^2$  \\
    &   &      & $+F^{\alpha\beta}
 \Pi_{\alpha\dot\alpha}\Pi_{\beta\dot\beta}
 \bar J^{\dot\alpha\dot\beta}$ \\
   \midrule
            $\mathbb{K}_p$       & $\Pi_{\alpha\dot\alpha}, \bar{J}_{\dot\alpha\dot\alpha}, Q$  & (\ref{29oct1})      & $C_1=Q$   \\
                  &   &       & $\tilde{C}_6=
 \frac{Q^2}{4}f^2\bar J^2
 +\frac14(\Pi^2)^2$  \\
    &   &      & $+Qf^{\alpha\beta}
 \Pi_{\alpha\dot\alpha}\Pi_{\beta\dot\beta}
 \bar J^{\dot\alpha\dot\beta}$ \\
    \midrule
              $\mathbb{S}_p$      & $\Pi_{\alpha\dot\alpha}, \bar{J}_{\dot\alpha\dot\alpha}, I^s,Q$  & (\ref{30oct2})      & $C_1=Q$  \\   
                       &   &      & ${C}'_2=\Pi^{\alpha\dot\alpha}\Pi_{\alpha\dot\alpha} - QI^s$ \\
                                        &   &       & $\tilde{C}_6=
 \frac{Q^2}{4}f^2\bar J^2
 +\frac14(\Pi^2)^2$  \\
    &   &      & $+Qf^{\alpha\beta}
 \Pi_{\alpha\dot\alpha}\Pi_{\beta\dot\beta}
 \bar J^{\dot\alpha\dot\beta}$ \\
        \bottomrule
    \end{tabular}
\end{table}

As an illustration, we compare the Casimir operators of the Maxwell algebra (\ref{27oct6}), given in (\ref{27oct10}), with the Casimir operators of (\ref{28oct5}), which is its direct self-dual counterpart. Firstly, the self-duality condition
\begin{equation}
\label{1nov1}
F_{\mu\nu}= -\frac{i}{2}\varepsilon_{\mu\nu\rho\lambda}F^{\rho\lambda},
\end{equation}
directly implies that $C_4$ and $C_5$ in (\ref{27oct10}) are proportional. Moreover, by using
\begin{equation}
\label{1nov2}
F_\rho{}^\nu (F^*)_{\nu\sigma} = - \frac{1}{4}\eta_{\rho\sigma}F_{\alpha\beta}(F^*)^{\alpha\beta}
\end{equation}
one can show that 
\begin{equation}
\label{1nov3}
 \tilde C_3=-\frac14 C_4\tilde C_2.
\end{equation}
In other words, the quartic Casimir operator $\tilde C_3$ of the Maxwell algebra is no longer independent for self-dual field strengths.
Besides that, the self-dual Maxwell algebra (\ref{28oct5}) has one more Casimir operator
\begin{equation}\label{1nov4}
 C_6=
 \frac{1}{4}F^2\bar J^2
 +F^{\alpha\beta}
 \Pi_{\alpha\dot\alpha}\Pi_{\beta\dot\beta}
 \bar J^{\dot\alpha\dot\beta}
 +\frac14(\Pi^2)^2,
\end{equation}
that does not have a counterpart in (\ref{27oct10}). 
A detailed derivation of (\ref{1nov4}) is given in Appendix \ref{B}.
Thus, not only do the two Casimir operators $\tilde C_2$ and $\tilde C_3$ of the Maxwell algebra degenerate for self-dual field strengths,
but the associated representation theory in the self-dual case also has further structure, as shown by the presence of the additional Casimir operator $C_6$.

For the deformed chiral Poincaré algebra (\ref{28oct1}), with which we will be concerned in what follows, the Casimir operators are given by $C_6$ and $F_{\alpha\alpha}$.
Let us emphasise that 
it does not even have a counterpart of the Casimir operator $C_2$, which for free fields in constant electromagnetic backgrounds is associated with the mass squared
(\ref{27oct12}).
These differences between representations of the more familiar Maxwell algebras and those of the deformed chiral Poincaré algebra also appear in the orbit method, as we will discuss in the following sections.
Our notation for the various Lie algebras mentioned in the last two sections, together with their commutation relations and the associated Casimir operators, is summarised in Table \ref{table1}.

\section{Our program}
\label{sec:prog}

As mentioned in the introduction, our eventual goal is to construct a field-theoretic description of chiral higher-spin holography in flat space. In particular, we would like to obtain such a description for the chiral flat-space singleton.
 One expects that chiral higher-spin holography has the standard geometric features of a holographic duality. That is, one of the theories involved lives in the bulk of a certain spacetime, while the other lives on its boundary.
Since the deformed translations of the deformed chiral Poincaré algebra obey the same commutation relations as those of the Maxwell algebra,
with the field strength now self-dual, one can expect
that representations of the former can likewise be interpreted as fields in the Minkowski bulk in the presence of non-trivial constant electromagnetic fields.
One also expects that chiral flat-space singletons should be interpreted as fields that live on the boundary of Minkowski space, with additional background structure on the boundary corresponding to the bulk electromagnetic fields.

As we saw in section \ref{sec:maxwell-review}, the connection between representations of the Maxwell algebra and fields in constant electromagnetic backgrounds is rather non-trivial. The associated boundary picture is even less clear.
Because of that, it seems natural to start by clarifying how representations of the deformed chiral Poincaré algebra are realised as bulk fields.
Since the chiral flat-space singleton is expected to have too few degrees of freedom to be identified with a bulk field, we will consider a larger family of representations.
 Then, by considering the near-boundary expansion of the associated equations of motion, we will be able to reconstruct the corresponding boundary field-theoretic descriptions. We also expect that our holographic setup is not limited to higher-spin theories.
Thus, understanding the representation theory of the deformed chiral Poincaré algebra beyond the singleton representation may prove useful for the description of other dual pairs.
 
 Below we will study representations of the deformed chiral Poincaré algebra (\ref{28oct1}). More specifically, we will classify and explicitly realise projective unitary irreducible representations of the deformed chiral Poincaré algebra in Klein signature in a particular sector that contains the chiral flat-space singleton representation.
 
 A few remarks are in order. Firstly, as we will show, this algebra does not have any non-trivial central extensions. It therefore has no genuine projective representations, and it suffices to study the ordinary ones.
 
Secondly,
strictly speaking, we have only practical reasons to insist on the unitarity of representations of (\ref{28oct1}). Chiral higher-spin holography is usually understood as a partial result in Lorentzian signature that requires a parity-invariant completion. The physically relevant requirement here is unitarity in Lorentzian rather than Klein signature. At the same time, unitary representations in one signature can typically be obtained by analytic continuation from unitary representations in another signature, provided that this continuation is accompanied by analytic continuation in the representation labels.
Thus, although the unitary irreducible representations of the putative physical version of the deformed chiral Poincaré algebra will have to be classified separately, we expect that the representations we will construct are still closely related to the physically relevant ones.
On the practical side, tools that would allow one to establish a comprehensive classification of irreducible representations of non-semisimple Lie algebras are not available.
At the same time, if unitarity is required, the irreducible representations of algebras like (\ref{28oct1}) can be systematically classified using a combination of the orbit method \cite{Kirillov_1962} and the theory of induced representations \cite{Mackey1958Extensions}. See \cite{Mackey1968Induced,Kostant1970,Barut1986,Kirillov2004} for a review and \cite{Barnich:2014kra,Barnich:2015uva,Figueroa-OFarrill:2023vbj,Figueroa-OFarrill:2023qty,Basile:2023vyg,Joung:2024akb,Neri:2025fsh} for recent applications in physics.

Finally, as we mentioned above, the deformed chiral Poincaré algebra was obtained by applying the construction of \cite{Eastwood:2002su} to the chiral higher-spin algebra.
This construction is purely algebraic. We therefore have no reason to insist on any particular way of integrating (\ref{28oct1}) to a Lie group. At the same time,
 the methods of \cite{Kirillov_1962} and \cite{Mackey1958Extensions} apply to Lie groups, and Lie group elements do appear at intermediate steps of the construction. For definiteness, we proceed by integrating the deformed chiral Poincaré algebra to a Lie group $ \mathcal K$ whose
elements, labelled by triples $(a^{\alpha\dot\alpha}, b^{\alpha\alpha}, g^{\dot\alpha}{}_{\dot\beta})$, are given by
\begin{equation}
\label{9nov1}
k^{\dot\alpha}{}_{\dot\beta}(a,b,g) = \exp{i\left(a^{\alpha\dot\alpha}\Pi_{\alpha\dot\alpha}+b^{\alpha\alpha}F_{\alpha\alpha}\right)} \cdot g^{\dot\alpha}{}_{\dot\beta}, \qquad  {\rm{det}}(g)=1
\end{equation}
with the following composition law
\begin{equation}\label{9nov2}
    k(a, b,g) k(a^{\prime}, b^{\prime},g')=k(a^{\prime\prime},b^{\prime\prime},g^{\prime\prime}),
\end{equation}
where
\begin{equation}\label{9nov3}
\begin{split}
a^{\prime\prime}{}^{\alpha\dot\alpha}&= a^{\alpha\dot\alpha} + g^{\dot\alpha}{}_{\dot\beta}a^{\prime}{}^{\alpha\dot\beta},\\
b^{\prime\prime}{}^{\alpha\alpha}&= b^{\alpha\alpha} + b^{\prime}{}^{\alpha\alpha}-\frac{1}{2}\epsilon_{\dot\tau\dot\kappa}a^{\alpha\dot\tau}g^{\dot\kappa}{}_{\dot\beta}a^{\prime}{}^{\alpha\dot\beta},\\
g^{\prime\prime}{}^{\dot\alpha}{}_{\dot\beta}&= g^{\dot\alpha}{}_{\dot\gamma} g^{\prime}{}^{\dot\gamma}{}_{\dot\beta}.
    \end{split}
\end{equation}
The group is the semidirect product of a normal subgroup $\mathcal N$ generated by $\{\Pi_{\alpha\dot\alpha},F_{\alpha\alpha}\}$ and the subgroup $\mathcal L$ generated by
$\bar J_{\dot\alpha\dot\alpha}$
\begin{equation}
\label{9nov4}
    \mathcal K=\mathcal N\rtimes \mathcal L, \qquad \mathcal L = SL(2,\mathbb{R}).
\end{equation}
At the infinitesimal level, the Lie algebra $\mathbb X$ of $\mathcal N$ is the maximal ideal of the deformed chiral Poincaré algebra.
Though $ \mathcal K$ will be used at intermediate steps of our analysis, we will ignore the associated global issues.

All unitary irreducible representations of $ \mathcal K$ can be systematically constructed as follows. 
Since $\mathcal K$ has a normal subgroup $\mathcal N$, we can apply the method of induced representations \cite{Mackey1958Extensions}
to classify the unitary irreducible representations of $\mathcal K$ once the unitary irreducible representations of $\mathcal N$ are known.
At the same time, the Lie algebra $\mathbb X$ of $\mathcal N$ is two-step nilpotent. That is,
\begin{equation}
\label{9nov5}
[\mathbb X,[\mathbb X,\mathbb X]]=0.
\end{equation}
For nilpotent Lie groups, unitary irreducible representations can be systematically constructed using the orbit method \cite{Kirillov_1962}. Within this method one shows that the unitary irreducible representations of a nilpotent group can be classified by its coadjoint orbits. It also provides a concrete construction of these representations.
In what follows we will rely on these standard results in order to argue that our construction does give a complete classification of representations in the sectors considered.
At the same time, for the explicit realisations we will often use more familiar field-theoretic methods.

In the remaining part of this section we will show that the deformed chiral Poincaré algebra does not admit non-trivial central extensions and briefly review the orbit method and the method of induced representations.

\subsection{Central extensions of the chiral Poincaré algebra}\label{central21nov}

In this subsection we will show that the chiral Poincaré algebra defined by the commutation relations
\begin{equation}
\label{21nov5}
[\bar J_{\dot\alpha\dot\alpha},\bar J_{\dot\beta\dot\beta}]=-4i\,\epsilon_{\dot\alpha\dot\beta}\bar J_{\dot\alpha\dot\beta},\quad [\Pi_{\alpha\dot\alpha},\bar J_{\dot\beta\dot\beta}]=-2i\,\epsilon_{\dot\alpha\dot\beta}\Pi_{\alpha\dot\beta},\quad [\Pi_{\alpha\dot\alpha},\Pi_{\beta\dot\beta}]=0
\end{equation}
has the deformed chiral Poincaré algebra as its maximal central extension. As a consequence, the latter algebra does not itself have any non-trivial central extensions.

As is well known \cite{Barut1986}, $sl(2,\mathbb{R})$ does not admit non-trivial central extensions. In other words, all central extensions of $sl(2,\mathbb{R})$ that are compatible with the Jacobi identity can be removed by redefinitions of its generators.
 We will assume that these redefinitions have been made for the $sl(2,\mathbb{R})$ subalgebra of (\ref{21nov5}). Thus, the most general central extension of (\ref{21nov5})
 that needs to be considered
 is of the form 
\begin{equation}
\label{21nov6}
\begin{split}
[\bar J_{\dot\alpha\dot\alpha},\bar J_{\dot\beta\dot\beta}]&=-4i\,\epsilon_{\dot\alpha\dot\beta}\bar J_{\dot\alpha\dot\beta},\\
 [\Pi_{\alpha\dot\alpha},\bar J_{\dot\beta\dot\beta}]&=-2i\,\epsilon_{\dot\alpha\dot\beta}\Pi_{\alpha\dot\beta}+iC_{\alpha\dot\alpha,\dot\beta\dot\beta},\\
 [\Pi_{\alpha\dot\alpha},\Pi_{\beta\dot\beta}]&=i\epsilon_{\dot\alpha\dot\beta}F_{\alpha\beta}+i\epsilon_{\alpha\beta}\bar{G}_{\dot\alpha\dot\beta},
\end{split}
\end{equation}
where $C$, $F$ and $G$ are three independent central terms and $C$ is symmetric in its last two indices. The form of the central terms on the right-hand side of the last equation is dictated by the antisymmetry of the commutator on the left-hand side.

We start by considering the Jacobi identity
\begin{equation}
\label{21nov7}
[\bar J_{\dot\alpha\dot\alpha},[\bar J_{\dot\beta\dot\beta},\Pi_{\gamma\dot\gamma}]]+
[\Pi_{\gamma\dot\gamma}, [\bar J_{\dot\alpha\dot\alpha},\bar J_{\dot\beta\dot\beta}]]+
[\bar J_{\dot\beta\dot\beta},[\Pi_{\gamma\dot\gamma},\bar J_{\dot\alpha\dot\alpha}]]=0.
\end{equation}
It does not feature the commutator $[\Pi,\Pi]$, so the only central term that contributes to this equation is $C$. 
Moreover, since the Jacobi identity for the undeformed algebra (\ref{21nov5}) is satisfied, all $C$-independent terms cancel out. 
A direct computation shows that (\ref{21nov7}) reduces to
\begin{equation}
\label{21nov8}
2 \epsilon_{\dot\gamma\dot\beta}C_{\gamma\dot\beta,\dot\alpha\dot\alpha}+4 \epsilon_{\dot\alpha\dot\beta}C_{\gamma\dot\gamma,\dot\alpha\dot\beta}
-2 \epsilon_{\dot\gamma\dot\alpha}C_{\gamma\dot\alpha,\dot\beta\dot\beta} =0.
\end{equation}
Taking its contraction with $\epsilon^{\dot\alpha\dot\beta}$, one finds
\begin{equation}
\label{8dec5}
-C_{\gamma\dot\beta,\dot\gamma\dot\alpha}-C_{\gamma\dot\alpha,\dot\gamma\dot\beta}
+\epsilon_{\dot\gamma\dot\beta}C_{\gamma}{}^{\dot\tau}{}_{,\dot\tau\dot\alpha}+\epsilon_{\dot\gamma\dot\alpha}C_{\gamma}{}^{\dot\tau}{}_{,\dot\tau\dot\beta}
-4 C_{\gamma\dot\gamma,\dot\alpha\dot\beta}=0.
\end{equation}
Consider the decomposition
\begin{equation}
\label{8dec6}
C_{\alpha\dot\alpha,\dot\beta\dot\beta} = \epsilon_{\dot\alpha\dot\beta}K_{\alpha\dot\beta}+L_{\alpha,\dot\alpha\dot\beta\dot\beta},
\end{equation}
where $L$ is totally symmetric in its dotted indices. It is not hard to see that (\ref{8dec5}) sets $L$ to zero. In turn, the term $K$ can be removed by redefining $\Pi$.

Once the $C$ term has been removed from the right-hand side of the second equation in (\ref{21nov6}), the generator $\Pi_{\alpha\dot\alpha}$ transforms under $sl(2,\mathbb{R})$ as a pair of spinors. Then $sl(2,\mathbb{R})$ covariance implies that the central extension of the last equation in (\ref{21nov6}) by $\bar{G}$ is incompatible with the Jacobi identity.
In turn, the $F$ term is compatible with the Jacobi identity and gives the deformed chiral Poincaré algebra. Since neither $\Pi$ nor $\bar{J}$ appears on the right-hand side of the last equation in (\ref{21nov6}), such a central extension cannot be removed by redefining the generators of the chiral Poincaré algebra.

\subsection{The orbit method}

In this section we will briefly review the orbit method \cite{Kirillov_1962}.

For an Abelian Lie algebra $\mathbb A$, its unitary irreducible representations are one-dimensional. Accordingly, these can be identified with elements $A^*$ of its dual space $\mathbb A^*$,
\begin{equation}
\label{9nov9}
dV_{A^*}(A) = A^*(A), \quad A \in \mathbb A.
\end{equation}
The associated representations of the  Lie group $\mathcal A$ are then constructed via the exponential map
\begin{equation}
\label{9nov10}
V_{A^*}(\exp{(iA)}) = \exp{(idV_{A^*}(A))} = \exp{(i A^*(A))}.
\end{equation}

This idea can be extended to representations of nilpotent groups $\mathcal N$.  
Let $\mathbb X$ and $\mathbb X^*$ denote the Lie algebra of $\mathcal N$ and its dual, respectively.
For an element $X^*$ of $\mathbb X^*$, one constructs a maximal subalgebra $\mathbb X_{X^*}$ of $\mathbb X$ such that
\begin{equation}
\label{9nov11}
X^*([\mathbb X_{X^*},\mathbb X_{X^*}])=0.
\end{equation}
Then, for the Lie group
\begin{equation}
\label{9nov12}
\mathcal N_{X^*} = \exp{i \mathbb X_{X^*}}
\end{equation}
one obtains a one-dimensional representation as in (\ref{9nov10}),
\begin{equation}
\label{9nov13}
W_{X^*}(\exp{(iY)}) = \exp{(i X^*(Y))}, \qquad Y\in \mathbb X_{X^*}.
\end{equation}
Finally, the corresponding representation $V_{X^*}$ of $\mathcal N$ is induced from the representation $W_{X^*}$ of $\mathcal N_{X^*}$.

This discussion shows the relevance of the dual spaces $\mathbb A^*$ and $\mathbb X^*$ to the construction of unitary irreducible representations of the respective Lie groups.
Namely, each element of the dual of the Lie algebra can be used to define the associated unitary irreducible representation via the steps outlined above. At the same time, in general,
representations so defined may be unitarily equivalent.

In order to see this, one considers the representations $V^m_{X^*}$ obtained from $V_{X^*}$ via conjugation $n\to m n m^{-1}$,
\begin{equation}
\label{1dec2}
V^m_{X^*}(n) \equiv V_{X^*}(mnm^{-1}) = V_{X^*}(m)V_{X^*}(n)V^{-1}_{X^*}(m), \qquad n,m \in \mathcal N.
\end{equation}
The last equality shows that the representations $V^m_{X^*}$ and $V_{X^*}$ are unitarily equivalent. Moreover, one can show that
the linear functional defining   $V^m_{X^*}$  is related to $X^*$ through the coadjoint action of $m^{-1}$
\begin{equation}
\label{7dec1}
V^m_{X^*}(n) = V_{{\rm Ad}_{m^{-1}}^*X^*}(n).
\end{equation}
 It is easier to see this in the Abelian case. Namely,
\begin{equation}
\label{9nov14}
\begin{split}
V^b_{A^*}(\exp{(iA)})& \equiv V_{A^*}(b\exp{(iA)}b^{-1})=V_{A^*}(\exp{(i{\rm Ad}_bA)})\\
&= \exp{(i A^*({\rm Ad}_b A))} =  \exp{(i ({\rm Ad}^*_{b^{-1}}A^*)( A))} = V_{{\rm Ad}_{b^{-1}}^*A^*}(\exp{(iA)}),
\end{split}
\end{equation}
where ${\rm Ad}_b$ is the adjoint action. For Abelian Lie groups, both the adjoint and the coadjoint actions are trivial.
Accordingly, the coadjoint orbit of $A^*$, which by definition is formed by all elements  ${\rm Ad}_{b}^*A^*$ with $b\in \mathcal A$, consists of a single element.
In turn, for non-Abelian Lie groups, the coadjoint orbits may be non-trivial. By (\ref{1dec2}) and (\ref{7dec1}), the representations associated with points on the same orbit are unitarily equivalent.
Conversely, one can show that unitary irreducible representations associated with different coadjoint orbits are not unitarily equivalent.

In summary, inequivalent unitary irreducible representations of the nilpotent group $ \mathcal N$ are classified by its coadjoint orbits.
Within this approach, the orbit labels act as characters in the respective representations. That is, like the Casimir operators, these labels act diagonally and distinguish inequivalent unitary irreducible representations.
 Though we will use the orbit method in order to classify and label unitary irreducible representations of $ \mathcal N$, our explicit construction of these representations
 will rely on the observation that these representations reduce directly to representations of the Heisenberg group.

\subsection{The method of induced representations}

Once the unitary irreducible representations of $ \mathcal N$ are known, one can find all the unitary irreducible representations of $\mathcal K$
using the method of induced representations \cite{Mackey1958Extensions}.
It generalises the familiar method of induced representations typically used to classify the unitary irreducible representations of the
Poincaré group \cite{Wigner:1939cj}.
In the present case it amounts to implementing the following steps.
\begin{enumerate}
\item \label{prog1} For every unitary irreducible representation $V$ of  $\mathcal N$,
\begin{equation}
\label{9nov5x1}
V: \quad n \to V(n), \quad n\in \mathcal N,
\end{equation}
 one considers the action of the group $\mathcal K$ by conjugation, $n\to knk^{-1}$,
\begin{equation}
\label{9nov6}
k: \quad V\to V^k \quad (k\in \mathcal K), \qquad V^k(n) = V(knk^{-1}), \quad \forall\; n\in \mathcal N.
\end{equation}
For a given representation $V$, one defines its stabiliser $\mathcal S_V$ as the maximal subgroup of $\mathcal K$ such that $V^k$ is unitarily equivalent to $V$.
With the representations of $\mathcal N$ labelled by the coadjoint orbits of $\mathcal N$, the action (\ref{9nov6}) gives the coadjoint action of $\mathcal K$ on these orbits.
Accordingly, $\mathcal S_V$ is the stabiliser of the coadjoint orbit of $\mathcal N$ associated with $V$ under the coadjoint action of $\mathcal K$.
From (\ref{1dec2}) it follows that   $\mathcal N\subseteq\mathcal S_V$.
\item \label{prog2} Choosing any representative $V$ for each coadjoint orbit of $\mathcal N$, one constructs all the unitary irreducible representations $R_V$ of $\mathcal S_V$ whose restrictions to $\mathcal N$ are direct sums of copies of $V$. In other words,
\begin{equation}
\label{9nov8}
R_V(n) \cong V(n) \otimes I_{H}, \quad  \forall\; n\in \mathcal N,
\end{equation}
where $ I_{H}$ is the identity operator on an additional Hilbert space $H$.
To implement this step, it is sufficient to find all the unitary irreducible representations of $\mathcal S_V/{\mathcal N}$ and a unitary irreducible representation of $\mathcal S_V$ whose restriction to $\mathcal N$ is unitarily equivalent to $V$.
At the Lie algebra level, this construction is reviewed in Appendix \ref{C}.
\item \label{prog3} Finally, one induces a representation $U^R{}_V$ of $\mathcal K$ from the representation $R_V$ of $\mathcal S_V$ in the standard way.
\end{enumerate}

In the following sections we will implement the program outlined above. Namely, in section \ref{nullorbitsx1} we will classify the unitary irreducible representations of
$\mathbb{X}$
  in terms of the coadjoint orbits of ${\mathcal N}$. We will also provide explicit realisations of these representations by relating them to representations of the Heisenberg group.
Then, focusing on two particular classes of orbits of ${\mathcal N}$, we will classify and explicitly construct the associated unitary irreducible representations of the deformed chiral Poincaré algebra $\mathbb{K}$ in sections \ref{sec:6} and \ref{sec:7}.


\section{Unitary irreducible representations of $\mathbb X$ from coadjoint orbits}\label{nullorbitsx1}

In this section we classify and explicitly construct the  unitary irreducible representations of the  nilpotent ideal $\mathbb X$.

\subsection{Coadjoint orbits}
We start with the analysis of the coadjoint orbits of the nilpotent Lie group $\mathcal N$ in question. It is the subgroup of (\ref{9nov1}) defined by $g^{\dot\alpha}{}_{\dot\beta}=\delta^{\dot\alpha}{}_{\dot\beta}$. Its elements can be written as
\begin{equation}\label{Liealgebrax1}
n(a,b)=\exp{(iX(a,b))},\quad  \quad X(a,b)=a^{\alpha\dot\alpha}\Pi_{\alpha\dot\alpha}+b^{\alpha\alpha}F_{\alpha\alpha}\in \mathbb X,
\end{equation}
where $\mathbb X$ is the Lie algebra of $\mathcal N$. The respective composition rule can be read off from (\ref{9nov2}) and (\ref{9nov3}),
\begin{equation}\label{9nov2x1}
    n(a, b) n(a^{\prime}, b^{\prime})=n(a^{\prime\prime},b^{\prime\prime}),
\end{equation}
where
\begin{equation}\label{9nov3x1}
\begin{split}
a^{\prime\prime}{}^{\alpha\dot\alpha}&= a^{\alpha\dot\alpha} + a^{\prime}{}^{\alpha\dot\alpha},\\
b^{\prime\prime}{}^{\alpha\alpha}&= b^{\alpha\alpha} + b^{\prime}{}^{\alpha\alpha}-\frac{1}{2}\epsilon_{\dot\tau\dot\kappa}a^{\alpha\dot\tau}a^{\prime}{}^{\alpha\dot\kappa}.
    \end{split}
\end{equation}
The dual space $\mathbb X^{*}$ consists of linear functionals $X^{*}$ on $\mathbb X$ that act by
\begin{equation}\label{9nov15}
X^{*}(p,f)(X(a, b))=a^{\alpha\dot\alpha}p_{\alpha\dot\alpha}+b^{\alpha\alpha}f_{\alpha\alpha}.
\end{equation}
Here $p_{\alpha\dot\alpha}$ and $f_{\alpha\alpha}$ are the coordinates of $X^{*}$ in the dual basis.

For an infinitesimal element $n(\zeta,\xi)$ near the identity, the adjoint action follows from \eqref{9nov3x1}
\begin{equation}\label{coadjoint}
    \text{Ad}_{n(a,b)} n(\zeta,\xi)=n(a, b)n(\zeta, \xi)n^{-1}(a,  b)=n(\zeta,\xi'), \qquad \xi^{\prime}{}^{\gamma\gamma}=\xi^{\gamma\gamma}-\epsilon_{\dot\tau\dot\kappa}a^{\gamma\dot\tau}\zeta^{\gamma\dot\kappa}.
\end{equation}
Accordingly, Lie algebra elements transform as
\begin{equation}
\label{9nov16}
 \text{Ad}_{n(a,b)} X(\zeta,\xi) = X(\zeta,\xi'). 
\end{equation}
The coadjoint action $ \text{Ad}^*_{n(a,b)}$ on $\mathbb X^*$ is defined by the requirement that (\ref{9nov15}) remain invariant
when $X$ transforms as in (\ref{9nov16}). In terms of the dual coordinates, this gives
\begin{equation}
\label{9nov17}
 \text{Ad}^*_{n(a,b)} X^*(p,f) = X^*(p',f), \qquad  p'_{\alpha\dot\alpha}=p_{\alpha\dot\alpha}+\epsilon^{\gamma\beta}a_{\gamma\dot\alpha}f_{\alpha\beta}.
\end{equation}
We will now discuss different classes of coadjoint orbits generated by (\ref{9nov17}).

Under the coadjoint action (\ref{9nov17}), $f$ does not change, while $p$ undergoes $f$-dependent shifts. Accordingly, each coadjoint orbit has a fixed value of $f$.
At the same time, the structure of the orbits in $p$-space can be more involved and depends on the class of $f$.

The simplest case for $f$ is $f=0$. In this case the coadjoint action (\ref{9nov17}) leaves $p$ invariant. Thus, one finds a family of orbits parametrised by $p$, each consisting of a single point,
\begin{equation}
\label{10nov1}
O_p \equiv X^*(p,0), \qquad (p\in \mathbb{R}^4).
\end{equation}

Another class of orbits corresponds to $\det{f}\ne 0$. Since $f$ is invertible, for any $p$ and $p'$ equation (\ref{9nov17}) can be solved for $a$. This means that any two points in $p$-space belong to the same orbit. The coadjoint orbits of this class are therefore parametrised by invertible $f$ and span the entire $p$-space,
\begin{equation}
\label{10nov2}
O_f \equiv \bigcup_{p\in \mathbb{R}^4}X^*(p,f), \qquad (\det{f}\ne 0). 
\end{equation}

The two classes of orbits considered so far correspond to the cases where $f$ has rank zero and rank two, respectively. In the remaining class to consider, $f$ is of rank one, or equivalently null, as in (\ref{31oct1}),
\begin{equation}
\label{10nov2x1}
f_{\alpha\alpha}f^{\alpha\alpha}=0, \qquad f\ne 0,
\end{equation}
which we repeat here for convenience.
It is not hard to see that the following bispinor
\begin{equation}\label{10nov3}
     r_{\alpha\dot\alpha} =  \epsilon^{\kappa\tau}f_{\alpha\kappa}p_{\tau\dot\alpha} \equiv (f\cdot p)_{\alpha\dot\alpha}
\end{equation}
remains invariant under the coadjoint action (\ref{9nov17}) 
 \begin{equation}
 \label{10nov4}
r^{\prime}_{\alpha\dot\alpha}=\epsilon^{\kappa\tau}f_{\alpha\kappa}(p_{\tau\dot\alpha}+\epsilon^{\gamma\beta}a_{\gamma\dot\alpha}f_{\tau\beta})=\epsilon^{\kappa\tau}f_{\alpha\kappa}p_{\tau\dot\alpha}=r_{\alpha\dot\alpha}.
\end{equation}
Here we used the identity
\begin{equation}\label{10nov5}
\epsilon^{\kappa\tau} f_{\alpha\kappa}f_{\tau\beta}= -\frac{1}{2} f_{\rho\sigma}f^{\rho\sigma}\epsilon_{\alpha\beta}=-\det(f)\,\epsilon_{\alpha\beta}=0.
\end{equation} 
 In other words, the coadjoint action  preserves $r$.

 Now we would like to show that the coadjoint action is transitive on the two-di\-men\-sional planes in $p$-space defined by (\ref{10nov3}) with $r$ fixed.
 In other words, we would like to show that for any two points $p$ and $p'$ on such a two-dimensional plane, there is a parameter of the coadjoint action
  (\ref{9nov17}) that maps one point to the other.
 This will allow us to establish that $r$ does classify the coadjoint orbits in the given case.
 
 In order to do this, it is convenient to factorise $f$ as
 \begin{equation}
 \label{10nov6}
 f_{\alpha\alpha} = \frac{\sigma}{2}\lambda_\alpha\lambda_\alpha, \qquad \sigma\equiv {\rm sign}(f_{11}+f_{22}).
 \end{equation}
 The sign in (\ref{10nov6}) is necessary if we insist on $\lambda$ being real. Moreover, (\ref{10nov6}) does not determine $\lambda$ uniquely. Values of $\lambda$ with opposite signs correspond to the same $f$. In order to remove this ambiguity, we may require $\lambda_1>0$, or $\lambda_2>0$ when $\lambda_1=0$.

 In these terms, it is not hard to see that for any $p$ and $p'$ that correspond to the same $r$, one has
 \begin{equation}
 \label{10nov7}
 \epsilon^{\kappa\tau}f_{\alpha\kappa}(p'_{\tau\dot\alpha}-p_{\tau\dot\alpha} )=0
 \end{equation}
and their difference can be written in the form
  \begin{equation}
 \label{10nov8}
p'_{\alpha\dot\alpha}-p_{\alpha\dot\alpha} =\lambda_\alpha \bar{\nu}_{\dot\alpha} 
 \end{equation}
 for some $\bar\nu$. At the same time, with (\ref{10nov6}) the coadjoint action gives
  \begin{equation}
 \label{10nov9}
p'_{\alpha\dot\alpha}-p_{\alpha\dot\alpha} =  \frac{\sigma}{2} \lambda_\alpha \lambda^\gamma a_{\gamma\dot\alpha}. 
 \end{equation}
 It is easy to see that for $p$ and $p'$ satisfying (\ref{10nov8}), a suitable parameter $a$ of the coadjoint transformation mapping $p$ to $p'$ can always be found. Explicitly, 
  \begin{equation}
 \label{10nov10}
 a_{\gamma\dot\alpha} = 2\sigma \tau_\gamma \bar{\nu}_{\dot\alpha}, 
 \end{equation}
 where $\tau$ is any spinor satisfying 
 \begin{equation}\label{10nov11}
\lambda^\alpha \tau_\alpha=1.   
\end{equation}
 
 We will say that a bispinor is in the image of $f$ if it can be written in the form on the right-hand side of (\ref{10nov3}) for some $p$ and fixed $f$. Then our results on the coadjoint orbits in the null case can be summarised as
  \begin{equation}
\label{10nov11x1}
O_{r,f} \equiv \bigcup_{p: \;(f\cdot p)=r}X^*(p,f), \qquad ({\rm rank}(f) =1, \quad r\in {\rm Im}f).
\end{equation}
In other words, in addition to the null field strength $f$, these orbits are parametrised by $r$ in the image of $f$. Each orbit spans a two-dimensional plane in $p$-space defined by (\ref{10nov3}).
 Alternatively, we can use the parametrisation (\ref{10nov6}) for $f$. Then it is convenient to define the orbits via
 \begin{equation}\label{11nov12}
     \bar{\rho}_{\dot\alpha}= \lambda^\alpha p_{\alpha\dot\alpha} \equiv [\lambda\cdot p]_{\dot\alpha}
\end{equation}
instead of (\ref{10nov3}). In these terms, we have an alternative expression for the null orbits (\ref{10nov11x1}),
  \begin{equation}
\label{10nov13}
\begin{split}
O_{\bar\rho,\lambda,\sigma} &\equiv \bigcup_{p: \;[\lambda\cdot p]=\bar\rho}X^*\left(p,\frac{\sigma}{2}\lambda\lambda\right), \\
&\qquad  \big(\lambda\in (\mathbb{R}^2 \backslash\{ 0\}), \quad \bar\rho \in \mathbb{R}^2, \quad \sigma^2=1\big)/\big((\lambda,\bar\rho,\sigma)\sim(-\lambda,-\bar\rho,\sigma)\big).
 \end{split}
\end{equation}
This parametrisation of the orbits explicitly resolves the constraints ${\rm rank}(f) =1$ and $r\in {\rm Im}f$ in (\ref{10nov11x1}), which makes (\ref{10nov13}) easier to deal with.
 
 The classification (\ref{10nov1}), (\ref{10nov2}) and (\ref{10nov11x1}) of the coadjoint orbits of ${\mathcal N}$ is very similar to that found in \cite{Schrader:1972zd}, where the analogous nilpotent subgroup of the usual Maxwell group was studied. In fact, the results presented here can be obtained from \cite{Schrader:1972zd} by analytically continuing to Klein signature, imposing self-duality on $f$ and translating the vector formulas into spinor notation.

 \subsection{Unitary irreducible representations}
 
 In this section we explicitly construct unitary irreducible representations of  $\mathbb X$ that correspond to the coadjoint orbits found above. 
 
 For the orbit $O_p$ defined in (\ref{10nov1}), both $p$ and $f$ are characters of the representation. We thus find a family of one-dimensional unitary irreducible representations $dV_p$ labelled by $p\in \mathbb{R}^4$, in which $\Pi$ and $F$ act diagonally,
 \begin{equation}
 \label{13nov1}
dV_p( \Pi_{\alpha\dot\alpha}) = p_{\alpha\dot\alpha}, \qquad dV_p( F_{\alpha\alpha})=0. 
 \end{equation}
 
 Next, let us consider the orbit $O_{\bar\rho,\lambda,\sigma}$ defined in (\ref{10nov13}). In the corresponding representations the field strength generators still act diagonally,
  \begin{equation}
 \label{13nov1x1}
dV_{\bar\rho,\lambda,\sigma}( F_{\alpha\alpha}) = \frac{\sigma}{2}\lambda_\alpha\lambda_\alpha.
 \end{equation}
 Moreover, $\bar\rho$ provides another two characters, so
   \begin{equation}
 \label{13nov2}
dV_{\bar\rho,\lambda,\sigma}( \lambda^\alpha \Pi_{\alpha\dot\alpha} ) =   \bar{\rho}_{\dot\alpha}.
 \end{equation}
 Equation (\ref{13nov2}) tells us that in these representations two linear combinations of $\Pi_{\alpha\dot\alpha} $ commute with $\mathbb X$, while the remaining two do not commute with each other.
 The non-commuting combinations of the deformed translations can be isolated via the following decomposition 
 \begin{equation}\label{13nov3}
dV_{\bar\rho,\lambda,\sigma}(\Pi_{\alpha\dot\alpha})=\lambda_\alpha \bar\pi_{\dot\alpha}+
\tau_\alpha \bar\rho_{\dot\alpha},
\end{equation}
 where $\tau$ is an auxiliary spinor satisfying (\ref{10nov11}) and $\bar\pi_{\dot\alpha}$ denotes a pair of operators to be defined. Substituting (\ref{13nov3}) into the commutation relations for the deformed translations, with (\ref{13nov1x1}) taken into account, one finds
  \begin{equation}\label{13nov4}
[\bar\pi_{\dot\alpha}, \bar\pi_{\dot\beta}]= \sigma\frac{i}{2}\epsilon_{\dot\alpha\dot\beta}.
\end{equation}
 The commutation relation (\ref{13nov4}) is that of the Heisenberg group.  By the Stone--von Neumann theorem, its
irreducible unitary representation is unique up to unitary equivalence and can be realised on functions of one real variable \cite{Hall2013,Folland1989Harmonic}.
 In order to reproduce the realisation of the singleton representation (\ref{28oct2}) in the corresponding case, we choose
\begin{equation}\label{13nov5}
\bar\pi_{\dot 1}=-\frac{1}{\sqrt2} a, 
\qquad \bar\pi_{\dot 2}=-\sigma\frac{i}{\sqrt2}
\frac{\partial}{\partial a}.
\end{equation}
By substituting (\ref{13nov5}) into (\ref{13nov3}), we find the following realisation of the deformed translations
 \begin{equation}\label{13nov6}
dV_{\bar\rho,\lambda,\sigma}(\Pi_{\alpha\dot 1})= -\frac{1}{\sqrt2} a\lambda_\alpha +
\tau_\alpha \bar\rho_{\dot 1},
\qquad
dV_{\bar\rho,\lambda,\sigma}(\Pi_{\alpha\dot 2})=-\sigma\frac{i}{\sqrt2}
\frac{\partial}{\partial a}\lambda_\alpha +
\tau_\alpha \bar\rho_{\dot 2}.
\end{equation}

In summary, the unitary irreducible representations corresponding to the orbit $O_{\bar\rho,\lambda,\pm}$ can be realised by the operators in (\ref{13nov1x1}) and (\ref{13nov6}) acting on functions of a single real variable $a$. The latter fact can be rephrased by saying that these representations have Gel'fand-Kirillov (GK) dimension one.
Let us also remark that the action of the deformed translations in (\ref{13nov6}) depends on the auxiliary spinor $\tau$.
This dependence, however, is spurious in the sense that representations with different choices of $\tau$ are unitarily equivalent. This can be seen explicitly. Conjugation by finite deformed translations changes $\tau$ and establishes the unitary equivalence of these representations.

\begin{table}[htbp]
    \centering
    \caption{Unitary irreducible representations of the nilpotent ideal  $\mathbb X$.}
    \vspace{0.3cm}
    \label{table2}
    
    \begin{tabular}{c c c c}
        \toprule
        \textbf{Orbit} & \textbf{Characters} & \textbf{Explicit realisation} & \textbf{Dimension} \\
        \midrule
        $O_p$       & $f=0, \quad p\in \mathbb{R}^4$  & (\ref{13nov1})      & ${\rm dim}=1$ \\
           $O_{\bar\rho,\lambda,\sigma}$      &  $\lambda\in (\mathbb{R}^2 \backslash\{ 0\})/\mathbb{Z}_2, \quad \bar\rho \in \mathbb{R}^2, \quad \sigma=\pm 1$ &  (\ref{13nov1x1}), (\ref{13nov6})    & GK dim $=1$ \\
          $O_f$              &  $f:\, \det{f}\ne 0$   & (\ref{13nov7}), (\ref{13nov11})      & GK dim $=2$    \\
        \bottomrule
    \end{tabular}
\end{table}

Finally, we consider the case of orbits $O_f$ for which the field strength is non-degenerate, as in (\ref{10nov2}). It is convenient to represent the action of $F$ as
  \begin{equation}
 \label{13nov7}
dV_f (F_{\alpha\alpha}) = \frac{\sigma_1}{2}\lambda_\alpha\lambda_\alpha + \frac{\sigma_2}{2} \mu_\alpha\mu_{\alpha},
 \end{equation}
where $\sigma_1$ and $\sigma_2$ are two independent signs, while  $\lambda$ and $\mu$ are two linearly independent spinors. 
Then we look for the deformed translations in the form
 \begin{equation}\label{13nov8}
dV_{f}(\Pi_{\alpha\dot\alpha})=\lambda_\alpha \bar\pi_{\dot\alpha}+
\mu_\alpha \bar\theta_{\dot\alpha}.
\end{equation}
Taking the commutator of the deformed translations, we then find
\begin{equation}
\label{13nov9}
[\bar\pi_{\dot\alpha}, \bar\pi_{\dot\beta}]= \sigma_1\frac{i}{2}\epsilon_{\dot\alpha\dot\beta}, \qquad 
[\bar\theta_{\dot\alpha}, \bar\theta_{\dot\beta}]= \sigma_2\frac{i}{2}\epsilon_{\dot\alpha\dot\beta}, \qquad [\bar\pi_{\dot\alpha},\bar\theta_{\dot\beta}]=0.
\end{equation}
Thus, the problem again reduces to finding unitary irreducible representations of the Heisenberg group. It is convenient to realise (\ref{13nov9}) by the following operators
\begin{equation}\label{13nov10}
\bar\pi_{\dot 1}=-\frac{1}{\sqrt2} a, 
\qquad \bar\pi_{\dot 2}=-\sigma_1\frac{i}{\sqrt2}
\frac{\partial}{\partial a},
\qquad
\bar\theta_{\dot 1}=-\frac{1}{\sqrt2} b, 
\qquad \bar\theta_{\dot 2}=-\sigma_2\frac{i}{\sqrt2}
\frac{\partial}{\partial b}
\end{equation}
acting on a function of two real variables $a$ and $b$.
Accordingly, the associated GK dimension is two.
Finally, for the deformed translations we find
 \begin{equation}\label{13nov11}
 \begin{split}
dV_{f}(\Pi_{\alpha\dot 1})&= -\frac{1}{\sqrt2} a\lambda_\alpha -\frac{1}{\sqrt2} b\mu_\alpha ,
\\
dV_{f}(\Pi_{\alpha\dot 2})&=-\sigma_1\frac{i}{\sqrt2}
\frac{\partial}{\partial a}\lambda_\alpha 
-\sigma_2\frac{i}{\sqrt2}
\frac{\partial}{\partial b}\mu_\alpha.
\end{split}
\end{equation}

This completes our analysis of unitary irreducible representations of $\mathbb X$. Our results are summarised in Table \ref{table2}.


\section{Representations of $ \mathbb K$ induced from a null orbit with $\bar\rho\ne 0$}
\label{sec:6}

We now proceed to the construction of unitary irreducible representations of $ \mathbb K$ using the method of induced representations. It is not hard to see that the chiral flat-space singleton representation (\ref{28oct2}) restricts to a unitary irreducible representation of $\mathbb X$
associated with the null orbit $O_{\bar\rho,\lambda,\sigma}$ with $\bar\rho=0$ and $\sigma=1$.
Below we will construct more general representations of this type. More precisely, we will classify and explicitly realise unitary irreducible representations of the deformed chiral Poincaré algebra that can be induced from all null-orbit representations of $\mathbb X$. Representations that correspond to the other two types of coadjoint orbits of $\mathcal N$ will be studied elsewhere.
In the present section we consider null-orbit representations of $\mathbb X$ with $\bar\rho\ne 0$, while the case $\bar\rho= 0$ will be considered next.

\subsection{Identification of the stability subgroup}

In step \ref{prog1} of the program for constructing induced representations, we are instructed to consider the action of $ \mathcal K$ on $V_{\bar\rho,\lambda,\sigma}$ by conjugation (\ref{9nov6}) and find the stability subgroup of this representation. This amounts to considering the coadjoint action of $ \mathcal K$ on the coadjoint orbits $O_{\bar\rho,\lambda,\sigma}$ of $ \mathcal N$. Since, by construction, the coadjoint action of $ \mathcal N$ leaves its coadjoint orbits invariant, it only remains to determine how the $SL(2,\mathbb{R})$ factor of $ \mathcal K$ acts on them.
It is not hard to see that $SL(2,\mathbb{R})$ acts trivially on $\lambda_\alpha$, while $\bar\rho_{\dot\alpha}$ transforms as an $SL(2,\mathbb{R})$ spinor,
\begin{equation}
\label{14nov1}
g: \quad \bar\rho_{\dot\alpha} \to (g^{-1})_{\dot\alpha}{}^{\dot\beta} \bar\rho_{\dot\beta},\quad g\in SL(2,\mathbb{R}),
\end{equation}
as its index structure suggests. This can be verified explicitly, for example by letting $SL(2,\mathbb{R})$ act by conjugation on the left-hand sides of (\ref{13nov1x1}) and (\ref{13nov2}) and using the commutation relations of $ \mathcal K$.

For non-vanishing $\bar\rho$, its stability subgroup in $SL(2,\mathbb{R})$ is a one-dimensional non-compact group generated by
\begin{equation}\label{14nov2}
\mathbb{J}_{\bar{\rho}}\equiv \bar\rho^{\dot\alpha}\bar\rho^{\dot\beta}\bar J_{\dot\alpha\dot\beta}.
\end{equation}
Indeed, from the infinitesimal version of (\ref{14nov1}) one finds
\begin{equation}
\label{14nov3}
\delta_{\bar J_{\dot\alpha\dot\beta}}\bar\rho_{\dot\gamma}
= i\left( \epsilon_{\dot\gamma\dot\alpha}\bar\rho_{\dot\beta}
+ \epsilon_{\dot\gamma\dot\beta}\bar\rho_{\dot\alpha}
\right),
\end{equation}
so $\mathbb{J}_{\bar\rho}$ leaves $\bar\rho$ invariant
\begin{equation}   
\label{14mov4}
\delta_{\mathbb{J}_{\bar\rho}}\bar\rho_{\dot\gamma}=0.
\end{equation}
Therefore, the complete stability subgroup of $V_{\bar\rho,\lambda,\sigma}$ in $ \mathcal K$ for $\bar\rho\ne 0$ is 
\begin{equation}
\label{14nov5}
\mathcal S_{V_{\bar\rho,\lambda,\sigma}} = \mathcal N\rtimes {\mathbb R}_{\bar\rho} 
\end{equation}
with ${\mathbb R}_{\bar\rho} $ generated by $\mathbb{J}_{\bar{\rho}}$. Moreover, $SL(2,\mathbb{R})$ acts transitively on the locus $\bar\rho\ne 0$, so all $V_{\bar\rho,\lambda,\sigma}$ with non-vanishing $\bar\rho$ belong to the same coadjoint orbit of $ \mathcal K$.

\subsection{Representations of the stability subgroup}

Proceeding to step \ref{prog2} of the program for constructing induced representations, we should construct all the unitary irreducible representations of $S_{V_{\bar\rho,\lambda,\sigma}}$ whose restrictions to $ \mathcal N$
are direct sums of copies of $V_{\bar\rho,\lambda,\sigma}$, as in (\ref{9nov8}). Here $\bar\rho$ is fixed, with $\bar\rho\ne 0$, and we do not choose any special form for it.

In order to find the general solution to this problem, we will use the standard result that we briefly review in Appendix \ref{C}.
We will start by constructing a representation $R_{\bar\rho,\lambda,\sigma,0}$ of $S_{V_{\bar\rho,\lambda,\sigma}}$ whose restriction to $ \mathcal N$ is irreducible
and equivalent to $V_{\bar\rho,\lambda,\sigma}$
\begin{equation}
\label{14nov15x1}
dR_{\bar\rho,\lambda,\sigma,0}(X) = dV_{\bar\rho,\lambda,\sigma}(X), \qquad X\in \mathbb X.
\end{equation}
Considering that the ${\mathbb R}_{\bar\rho} $ factor in (\ref{14nov5}) is Abelian, its unitary irreducible representations are one-dimensional and are specified by a single character $k$.
Then, according to the aforementioned result, the general unitary irreducible representation $R_{\bar\rho,\lambda,\sigma,k}$ of $S_{V_{\bar\rho,\lambda,\sigma}}$ has the form
\begin{equation}
\label{14nov15}
\begin{split}
dR_{\bar\rho,\lambda,\sigma,k}(X)&=dV_{\bar\rho,\lambda,\sigma}(X), \qquad X\in \mathbb X,\\
dR_{\bar\rho,\lambda,\sigma,k}(\mathbb{J}_{\bar{\rho}})&=dR_{\bar\rho,\lambda,\sigma,0}(\mathbb{J}_{\bar{\rho}})+k, \qquad k\in \mathbb{R}.
\end{split}
\end{equation}
As a consequence, all unitary irreducible representations of 
$S_{V_{\bar\rho,\lambda,\sigma}}$ that satisfy (\ref{9nov8}) are, in fact, multiplicity-free when restricted to $ \mathcal N$.

To proceed, we therefore need to construct representations that extend $dV_{\bar\rho,\lambda,\sigma}$ in (\ref{13nov6}) to $\mathcal S_{V_{\bar\rho,\lambda,\sigma}}$ and act on the same Hilbert space of functions of a single variable $a$. Given the commutation relations of the deformed chiral Poincaré algebra (\ref{28oct1})
and our realisation of the deformed translations in terms of the $\bar\pi$ oscillators (\ref{13nov3}), we require
\begin{equation}\label{14nov16}
[dR_{\bar\rho,\lambda,\sigma,0}(\mathbb{J}_{\bar{\rho}}),\bar\pi_{\dot\gamma}]=-2i\bar\rho_{\dot\gamma}
\left(\bar\rho_{\dot\alpha}\bar\pi^{\dot\alpha}\right).
\end{equation}
It is convenient to choose the following particular solution of this equation
\begin{equation}\label{14nov17}
dR_{\bar\rho,\lambda,\sigma,0}(\mathbb{J}_{\bar{\rho}})=-{2\sigma}
\left(\bar\rho_{\dot\alpha}\bar\pi^{\dot\alpha}\right)^2,
\end{equation}
as can easily be verified using (\ref{13nov4}). The general solution of (\ref{14nov16}) then has the form
\begin{equation}\label{14nov17x1}
dR_{\bar\rho,\lambda,\sigma,k}(\mathbb{J}_{\bar{\rho}})=-{2\sigma}
\left(\bar\rho_{\dot\alpha}\bar\pi^{\dot\alpha}\right)^2+k,
\end{equation}
where $k$ can be identified with an arbitrary character of the ${\mathbb R}_{\bar\rho} $ factor. 

This completes the construction of all unitary irreducible representations of the stability subalgebra in the $\bar\rho\ne 0$ case. 
Before closing this section, let us note that with the stability subalgebra explicitly realised, we can compute the value of the Casimir operator $C_6$ of the deformed chiral Poincaré algebra given in (\ref{1nov4}) and thus relate it to the arbitrary ${\mathbb R}_{\bar\rho} $ character $k$.
A direct computation gives 
\begin{equation}\label{14nov18}
C_6(dR_{\bar\rho,\lambda,\sigma,k})=\frac{\sigma}{2}\left(dR_{\bar\rho,\lambda,\sigma,k}(\mathbb{J}_{\bar{\rho}}) +{2\sigma}(\bar\rho_{\dot\alpha}\bar\pi^{\dot\alpha})^2\right)=\sigma\frac{k}{2}.
\end{equation}
As a side remark, we note a similarity between $k$ and spin for the Poincaré group. Namely, while
the translations of the deformed chiral Poincaré algebra do not commute and the associated momenta cannot be defined, their component associated with $\bar\rho$ does act diagonally.
Thus, as the eigenvalue of the generator $\mathbb{J}_{\bar{\rho}}$ of the stability subgroup of $\bar\rho$, the character $k$ can be regarded as a counterpart of helicity for massless fields in Minkowski space.

\subsection{Induced representations of $ \mathbb K$}

As the last step of the program for constructing induced representations, we should induce representations of $ \mathcal K$ from the representations $R_{\bar\rho,\lambda,\sigma,k}$ of the stability subgroup $S_{V_{\bar\rho,\lambda,\sigma}}$. The representations $R_{\bar\rho,\lambda,\sigma,k}$ for all non-vanishing $\bar\rho$ form a single orbit of $ \mathcal K$. As a result, we will find a family of unitary irreducible representations $U_{\bar\rho\ne 0,\lambda,\sigma,k}$ labelled by $\lambda$, $\sigma$ and $k$.

The procedure of inducing a representation of a Lie group $ \mathcal K$ from a representation of its subgroup $S_{V_{\bar\rho,\lambda,\sigma}}$ is unambiguous in the following sense. Although some choices need to be made in the process, such as the choice of representatives in $ \mathcal K$ for the cosets in ${\mathcal K}/S_{V_{\bar\rho,\lambda,\sigma}}$, the resulting representations are unitarily equivalent. Depending on how these choices are made, the induced representation may have different explicit realisations, some more convenient than others.

 In order to obtain the induced representations in a convenient form, we will use a more heuristic approach motivated by field-theoretic methods
rather than the standard procedure used in the mathematical literature. 
Namely, we will propose natural extensions of the representations of the stability subalgebra constructed above to the full algebra $ \mathbb K$.
In order to realise the action of $sl(2,\mathbb{R})$, we will use functions of $sl(2,\mathbb{R})$ spinors.
We will then check whether these realisations give the correct representations of the stability subalgebra and, if necessary, we will impose additional covariant constraints.
That this procedure gives the desired representations follows from the uniqueness of induced representations in the sense explained above.

As an auxiliary result, we will use the known singleton representation (\ref{28oct2}) of the $sl(2,\mathbb{R})$ transformations. It can be written conveniently in terms of the $\bar\pi$ oscillators (\ref{13nov5}) as
\begin{equation}\label{16nov1}
dU_{\bar\rho= 0,\lambda,\sigma}(\bar{J}_{\dot\alpha\dot\alpha}) = -2\sigma \bar\pi_{\dot\alpha} \bar\pi_{\dot\alpha}.
\end{equation}
Compared with (\ref{28oct2}), the expression in (\ref{16nov1}) also allows for the additional sign $\sigma$ needed to keep the spinors $\lambda$ real, as in (\ref{13nov1x1}).

The $SL(2,\mathbb{R})$ orbit of any $\bar\rho\ne 0$ consists of all spinors $\bar\rho\in(\mathbb{R}^2 \backslash\{ 0\})$. Accordingly, it is natural to realise the Hilbert space of the corresponding representations in terms of wave functions
\begin{equation}
\label{16nov2}
\psi(a,\bar\rho), \quad a\in \mathbb{R}, \quad \bar\rho\in(\mathbb{R}^2 \backslash\{ 0\})
\end{equation}
of three real variables. Then we consider the following $sl(2,\mathbb{R})$ transformation law
\begin{equation}\label{16nov3}
dU_{\bar\rho\ne 0,\lambda,\sigma,0}(\bar{J}_{\dot\alpha\dot\alpha}) = -2\sigma \bar\pi_{\dot\alpha} \bar\pi_{\dot\alpha}+2i\bar\rho_{\dot\alpha}\frac{\partial}{\partial \bar\rho^{\dot\alpha}}.
\end{equation}
Here the first term is that of the singleton representation (\ref{16nov1}), while the second term is the standard action of $sl(2,\mathbb{R})$ on functions of $sl(2,\mathbb{R})$ spinors. 
In this manner we automatically obtain the correct commutation relations with the deformed translations (\ref{13nov3}). Evaluating $\mathbb{J}_{\bar{\rho}}$ in this representation, one easily sees that the last term in (\ref{16nov3}) does not contribute, while the first reproduces the value for $k=0$ given in (\ref{14nov17}).
Therefore, (\ref{16nov3}) defines the representation induced from $dR_{\bar\rho,\lambda,\sigma,k}$ when $k=0$.

\subsubsection{Constrained realisation}

In order to realise representations with a non-trivial character $k$, we introduce an auxiliary spinor $\bar\kappa$ and consider the space of functions
 \begin{equation}
\label{16nov4}
\chi(a,\bar\rho,\bar\kappa), \quad a\in \mathbb{R}, \quad \bar\rho\in(\mathbb{R}^2 \backslash\{ 0\}), \quad \bar\kappa \in\mathbb{R}^2.
\end{equation}
The spinor $\bar\kappa$ can be regarded as a counterpart of the polarisation vectors used in realisations of spinning fields in Minkowski space.
The $sl(2,\mathbb{R})$ transformations act naturally on (\ref{16nov4}) as
\begin{equation}\label{16nov5}
dU^{\psi}_{\bar\rho\ne 0,\lambda,\sigma}(\bar{J}_{\dot\alpha\dot\alpha}) = -2\sigma \bar\pi_{\dot\alpha} \bar\pi_{\dot\alpha}+2i\bar\rho_{\dot\alpha}\frac{\partial}{\partial \bar\rho^{\dot\alpha}}
+2i\bar\kappa_{\dot\alpha}\frac{\partial}{\partial \bar\kappa^{\dot\alpha}}.
\end{equation}
For spinning fields in Minkowski space, one has to impose additional constraints, such as tracelessness, transversality and a fixed degree of homogeneity in the polarisation vector, to describe irreducible representations. Likewise, the master
representation of $ \mathbb K$ defined by (\ref{16nov5}) is reducible and requires constraints.

The first constraint we impose is the requirement that the little-group character (\ref{14nov17x1}) take a fixed value $k$,
\begin{equation}
\label{16nov6}
dU^{\psi}_{\bar\rho\ne 0,\lambda,\sigma}(\mathbb{J}_{\bar{\rho}})\chi(a,\bar\rho,\bar\kappa) =\left(-{2\sigma}
\left(\bar\rho_{\dot\alpha}\bar\pi^{\dot\alpha}\right)^2+k\right)\chi(a,\bar\rho,\bar\kappa).
\end{equation}
Equivalently, (\ref{16nov6}) fixes the value of the Casimir operator $C_6$ according to (\ref{14nov18}).
Evaluating the left-hand side explicitly using (\ref{16nov5}), we find
\begin{equation}
\label{16nov7}
-2i\bar\rho_{\dot\alpha}\bar\rho_{\dot\beta}\bar\kappa^{\dot\alpha}
\frac{\partial}{\partial\bar\kappa_{\dot\beta}}\chi(a,\bar\rho,\bar\kappa) =k \chi(a,\bar\rho,\bar\kappa).
\end{equation}

The space of solutions of this equation is too large to describe the representation space of $dU_{\bar\rho\ne 0,\lambda,\sigma,k}$. Indeed, the GK dimension of the space of functions (\ref{16nov4}) is five,
and imposing the single equation (\ref{16nov7}) reduces it to four. The GK dimension of $dU_{\bar\rho\ne 0,\lambda,\sigma,k}$, however, is three. The representation of the stability subgroup contributes one, and the dimension of the orbit $\bar\rho\ne 0$ contributes two. Therefore, in order to describe the desired unitary irreducible representations, we need to supplement (\ref{16nov7}) with one more constraint.

 A suitable constraint should have two properties. Firstly, it should be $sl(2,\mathbb{R})$-invariant. Secondly, imposing it together with (\ref{16nov7}) should not generate any further independent constraints. The option we will use here is
 \begin{equation}
 \label{16nov8}
 (\bar\rho^{\dot\alpha}\bar\kappa_{\dot\alpha} -\ell)\chi(a,\bar\rho,\bar\kappa) =0,
 \end{equation}
where $\ell$ is an arbitrary real number. This constraint is manifestly $sl(2,\mathbb{R})$-invariant. Moreover, by
\begin{equation}
 \label{16nov9}
\left[\bar\rho_{\dot\alpha}\bar\rho_{\dot\beta}
\bar\kappa^{\dot\alpha}
\frac{\partial}{\partial\bar\kappa_{\dot\beta}}
,\bar\rho^{\dot\gamma}\bar\kappa_{\dot\gamma}\right]=0,
\end{equation}
(\ref{16nov7}) and (\ref{16nov9}) together generate no further constraints.
With (\ref{16nov8}) imposed, the equation (\ref{16nov7}) that fixes the stability subgroup character simplifies to
\begin{equation}
\label{16nov10}
2i\ell
\bar\rho_{\dot\beta}
\frac{\partial}{\partial\bar\kappa_{\dot\beta}}\chi(a,\bar\rho,\bar\kappa) =k \chi(a,\bar\rho,\bar\kappa).
\end{equation}
This equation shows that to describe representations with $k\ne0$ one has to require $\ell\ne0$. We also require $\ell\ne0$ for $k=0$, which will allow us to recover
the realisation (\ref{16nov3}) found previously. 

To summarise our results so far, we have obtained the following constrained realisation of the representations $dU_{\bar\rho\ne 0,\lambda,\sigma,k}$ of $ \mathbb K$.
The representation space consists of functions (\ref{16nov4}) subject to the constraints (\ref{16nov8}) and (\ref{16nov10}).
In this realisation, the $sl(2,\mathbb{R})$ generators act via (\ref{16nov5}), while the actions of the field strength generators and the deformed translations are given by (\ref{13nov1x1}) and (\ref{13nov3}), respectively.

\subsubsection{Unconstrained realisation}

For completeness, in this section we will solve the constraints (\ref{16nov8}) and (\ref{16nov10}) to obtain an unconstrained realisation of $dU_{\bar\rho\ne 0,\lambda,\sigma,k}$. Within this unconstrained realisation we will be able to demonstrate the unitarity of the representations constructed above. Moreover, we will show that the description (\ref{16nov3})
for the case $k=0$ arises as a particular case of the unconstrained formulation with arbitrary $k$.

 The general solution of (\ref{16nov8}) can be written as
\begin{equation}
\label{16nov12}
\chi(a,\bar\rho,\bar\kappa) = \delta(\bar\rho^{\dot\alpha}\bar\kappa_{\dot\alpha} -\ell) \varphi(a,\bar\rho,s),
\end{equation}
where 
\begin{equation}
\label{16nov13}
s\equiv \frac{\bar\nu^{\dot\alpha}\bar\kappa_{\dot\alpha}}{\bar\rho^{\dot\alpha}\bar\nu_{\dot\alpha}}
\end{equation}
and $\bar\nu^{\dot\alpha}$ is an auxiliary spinor. 
Next, by substituting (\ref{16nov12}) into (\ref{16nov10}) and solving the resulting equation, we find
\begin{equation}\label{16nov14}
\varphi(a,\bar\rho,s)= \exp\left(\frac{ik}{2\ell}s\right)
\psi(a,\bar\rho).
\end{equation}
Thus, as in the $k=0$ case, the representation space consists of functions of three real variables as in (\ref{16nov2}).

Applying the  $sl(2,\mathbb{R})$ transformation  (\ref{16nov5}) to the general solution, we find
\begin{equation}\label{16nov15}
\begin{split}
&dU^{\psi}_{\bar\rho\ne 0,\lambda,\sigma}(\bar{J}_{\dot\alpha\dot\alpha}) \chi(a,\bar\rho,\bar\kappa) \\
&\qquad = \delta(\bar\rho^{\dot\alpha}\bar\kappa_{\dot\alpha} -\ell) \left(-2\sigma \bar\pi_{\dot\alpha} \bar\pi_{\dot\alpha}+2i\bar\rho_{\dot\alpha}\frac{\partial}{\partial \bar\rho^{\dot\alpha}}
+2i\bar\kappa_{\dot\alpha}\frac{\partial}{\partial \bar\kappa^{\dot\alpha}}\right)\exp\left(\frac{ik}{2\ell}s\right)
\psi(a,\bar\rho)\\
&\qquad = \delta(\bar\rho^{\dot\alpha}\bar\kappa_{\dot\alpha} -\ell) \exp\left(\frac{ik}{2\ell}s\right)\\
&\qquad  \qquad\qquad \quad
\left(-2\sigma \bar\pi_{\dot\alpha} \bar\pi_{\dot\alpha}+2i\bar\rho_{\dot\alpha}\frac{\partial}{\partial \bar\rho^{\dot\alpha}}+\frac{ik}{\ell}\left(i\bar\rho_{\dot\alpha}\frac{\partial s}{\partial \bar\rho^{\dot\alpha}}
+i\bar\kappa_{\dot\alpha}\frac{\partial s}{\partial \bar\kappa^{\dot\alpha}}\right)\right)
\psi(a,\bar\rho).
\end{split}
\end{equation}
Accordingly,   $sl(2,\mathbb{R})$ acts on the  solution space represented by $\psi(a,\bar\rho)$ as
\begin{equation}
\label{16nov16}
\begin{split}
&dU_{\bar\rho\ne 0,\lambda,\sigma,k}(\bar{J}_{\dot\alpha\dot\alpha}) \psi(a,\bar\rho)\\
&\qquad =
\left(-2\sigma \bar\pi_{\dot\alpha} \bar\pi_{\dot\alpha}+2i\bar\rho_{\dot\alpha}\frac{\partial}{\partial \bar\rho^{\dot\alpha}}-\frac{k}{\ell}\left(\bar\rho_{\dot\alpha}\frac{\partial s}{\partial \bar\rho^{\dot\alpha}}
+\bar\kappa_{\dot\alpha}\frac{\partial s}{\partial \bar\kappa^{\dot\alpha}}\right)\right)
\psi(a,\bar\rho)\\
&\qquad\qquad\qquad\qquad =\left(-2\sigma \bar\pi_{\dot\alpha} \bar\pi_{\dot\alpha}+2i\bar\rho_{\dot\alpha}\frac{\partial}{\partial \bar\rho^{\dot\alpha}}
+k\frac{\bar\nu_{\dot\alpha}\bar\nu_{\dot\alpha}}{(\bar\rho^{\dot\beta}\bar\nu_{\dot\beta})^2}\right)
\psi(a,\bar\rho).
\end{split}
\end{equation}
One can easily see that for $k=0$ this reproduces the representations defined by (\ref{16nov3}).

Finally, as a consistency check, we demonstrate that the representations constructed above are both unitary and irreducible.
For all $k$, the invariant positive-definite sesquilinear product reads
\begin{equation}
\label{16nov11}
(\psi_1,\psi_2)\equiv
\int d^2\bar\rho\int da\,
\overline{\psi_1(a,\bar\rho)}
\psi_2(a,\bar\rho).
\end{equation}
As shown in \cite{Ponomarev:2022ryp}, the operators $\pi_{\dot\alpha}$ are Hermitian with respect to integration over $a$.
As a result, the first term on the right-hand side of (\ref{16nov16}) is also Hermitian. Similarly, as is well known, the second term, which represents the standard $sl(2,\mathbb{R})$ action on functions of spinors, is Hermitian with respect to integration over $\bar{\rho}$.
The additional $k$-dependent term on the right-hand side of (\ref{16nov16}) does not spoil the invariance of the product. Indeed,
it is algebraic and real, and thus the $sl(2,\mathbb{R})$ transformations given by (\ref{16nov16}) are Hermitian.
The irreducibility of the representations constructed above is clear. Indeed, the stability subgroup of $\bar{\rho}$ acts irreducibly on wave functions $\psi(a,\bar\rho)$ at fixed $\bar\rho$ by construction. Besides that, $SL(2,\mathbb{R})$ acts transitively on the set $\bar\rho\ne 0$. For the reader's convenience, we briefly summarise the results of this section in Table \ref{table3}.

\begin{table}[htbp]
    \centering
    \caption{Unitary irreducible representations of  $\mathbb K$ with ${\rm rank}f =1$ and $\bar\rho\ne 0$.}
    \vspace{0.3cm}
    \label{table3}
    
    \begin{tabular}{c c c}
        \toprule
       \textbf{Characters} & \textbf{Explicit realisation} & \textbf{Dimension} \\
        \midrule
            $\lambda\in (\mathbb{R}^2 \backslash\{ 0\})/\mathbb{Z}_2, \quad \sigma=\pm 1, \quad k\in \mathbb{R}$ &   (\ref{13nov1x1}), (\ref{13nov3}), (\ref{16nov16})   & GK dim $=3$   \\
        \bottomrule
    \end{tabular}
\end{table}


\section{Representations of $ \mathbb K$ induced from a null orbit with $\bar\rho= 0$}
\label{sec:7}

In this section we proceed to the construction of representations of $ \mathbb K$ associated with the coadjoint orbits $O_{\bar\rho= 0,\lambda,\sigma}$ of $ \mathcal N$.
Again, $SL(2,\mathbb{R})$ acts trivially on $\lambda_\alpha$. Moreover, all the $SL(2,\mathbb{R})$ transformations in (\ref{14nov1}) leave $\bar\rho=0$ invariant. Therefore, the
coadjoint $SL(2,\mathbb{R})$ orbit of $O_{\bar\rho= 0,\lambda,\sigma}$ consists of $O_{\bar\rho= 0,\lambda,\sigma}$ alone, and its stability subgroup is
the entire group   $ \mathcal K$ 
\begin{equation}
\label{17nov1}
\mathcal S_{V_{\bar\rho= 0,\lambda,\sigma}} = \mathcal N\rtimes SL(2,\mathbb{R}) = \mathcal K.
\end{equation}

As the next step, we should find all the unitary irreducible representations of $S_{V_{\bar\rho= 0,\lambda,\sigma}} $ whose restrictions to $\mathcal N$ are direct sums of copies of $V_{\bar\rho= 0,\lambda,\sigma}$, as in (\ref{9nov8}). Clearly, this completes the construction of the unitary irreducible representations of $ \mathcal K$ in this sector. Since $S_{V_{\bar\rho= 0,\lambda,\sigma}} $ is $ \mathcal K$ itself, the last step, in which one induces representations from the stability subgroup, is tautological.

We already know one unitary irreducible representation of $ \mathbb K$ in the null sector with $\bar\rho=0$, namely the chiral flat-space singleton representation. It is realised as (\ref{13nov1x1}), (\ref{13nov3}) and (\ref{16nov1}),
\begin{equation}
\label{17nov2}
\begin{split}
dU_{\bar\rho= 0,\lambda,\sigma}(\bar{J}_{\dot\alpha\dot\alpha}) &= -2\sigma \bar\pi_{\dot\alpha} \bar\pi_{\dot\alpha}, \\
dU_{\bar\rho= 0,\lambda,\sigma}(X) &= dV_{\bar\rho= 0,\lambda,\sigma}(X), \qquad X\in\mathbb{X}
\end{split}
\end{equation}
and the associated invariant norm is simply 
\begin{equation}
\label{17nov5}
(\psi_1,\psi_2)\equiv
 \int da\,
\overline{\psi_1(a)}
\psi_2(a).
\end{equation}

The chiral flat-space singleton representation remains irreducible when restricted to $ \mathbb X$. Thus, it can be used as the basis for applying the argument of Appendix \ref{C}.
Namely, all unitary irreducible representations of $ \mathbb K$ with property (\ref{9nov8}) can be constructed
from the singleton representation and from a unitary irreducible representation $T$ of $sl(2,\mathbb{R})$ as follows
\begin{equation}
\label{17nov3}
\begin{split}
dU_{\bar\rho=0,\lambda,\sigma,T}(X)&=dU_{\bar\rho=0,\lambda,\sigma}(X) \otimes I_{H_T}, \qquad X\in \mathbb X,\\
dU_{\bar\rho=0,\lambda,\sigma,T}(G)&=dU_{\bar\rho= 0,\lambda,\sigma}(G) \otimes I_{H_T}+I_{V_{\bar\rho= 0,\lambda,\sigma}}\otimes dT(G), \qquad G\in sl(2,\mathbb{R}).
\end{split}
\end{equation}
Here $I_{H_T}$ and $I_{V_{\bar\rho= 0,\lambda,\sigma}}$ are the identity operators on the Hilbert spaces of $T$ and of the singleton representation, respectively.
The classification of unitary irreducible representations of $sl(2,\mathbb{R})$ is well known. See, for example, \cite{gelfand1966generalized,Barut1986,Knapp2001} for a review.
It then yields the classification of unitary irreducible representations of $ \mathbb K$ in the sector of null orbits with $\bar\rho=0$ via (\ref{17nov3}) together with their explicit realisations.

For example, the representations of the deformed chiral Poincaré algebra associated with the principal series representations ${\cal P}^\varepsilon_s$ of $sl(2,\mathbb{R})$ can be realised on functions of a real variable $a$ and of an auxiliary $sl(2,\mathbb{R})$ spinor $\bar{\kappa}_{\dot\alpha}$. These functions have the form
\begin{equation}
\label{17nov9}
\psi(a,\bar\kappa)= |\bar\kappa|^{-1 + i s} \phi(a,\theta), \qquad \phi(a,\theta+\pi)=(-1)^{2\varepsilon} \phi(a,\theta),
\end{equation}
where 
\begin{equation}
\label{17nov8}
\bar\kappa_{\dot 1}=|\bar\kappa| \cos \theta,\qquad \bar\kappa_{\dot 2}=|\bar\kappa| \sin \theta.
\end{equation}
The principal series representations correspond to $s\in (\mathbb{R} \backslash\{ 0\})$ for $\varepsilon=\frac{1}{2}$ and 
$s\in \mathbb{R}$ for $\varepsilon=0$. Moreover, ${\cal P}^\varepsilon_s\simeq {\cal P}^\varepsilon_{-s}$.
In these terms, the $sl(2,\mathbb{R})$ action takes its usual form
\begin{equation}
\label{18nov1}
dU_{\bar\rho=0,\lambda,\sigma,{\cal P}^\varepsilon_s}(\bar{J}_{\dot\alpha\dot\alpha})=
 -2\sigma \bar\pi_{\dot\alpha} \bar\pi_{\dot\alpha} +2i\bar\kappa_{\dot\alpha}\frac{\partial}{\partial \bar\kappa^{\dot\alpha}}
\end{equation}
and
the associated invariant norm is 
\begin{equation}
\label{18nov2}
(\psi_1,\psi_2)\equiv
 \int da\, \int d\theta
\overline{\psi_1(a,\theta)}
\psi_2(a,\theta).
\end{equation}
In a similar manner one can promote any representation of $sl(2,\mathbb{R})$ to a representation of the deformed chiral Poincaré algebra in the sector of null field strengths with $\bar\rho=0$.

Note that since $sl(2,\mathbb{R})$ is semisimple and non-compact, all its non-trivial unitary irreducible representations are infinite-dimensional.
In this context the trivial representation of $sl(2,\mathbb{R})$ corresponds to the chiral flat-space singleton representation, which has GK dimension equal to one.
All other unitary irreducible representations of the deformed chiral Poincaré algebra in the $\bar\rho=0$ sector have GK dimension two. The dependence on $a$ contributes one, while the representation of $sl(2,\mathbb{R})$ contributes the other, since the non-trivial unitary irreducible representations of this algebra all have GK dimension one.
In this sense the chiral flat-space singleton representation is the shortest representation of the deformed chiral Poincaré algebra in the sector of null field strengths, just as the usual singleton representations are the shortest representations of $so(3,2)$. Moreover, using (\ref{17nov3}) and starting with a finite-dimensional representation of $sl(2,\mathbb{R})$, one can construct other short but non-unitary representations of the deformed chiral Poincaré algebra. This pattern is analogous to that of conformal fields, all of which, except for singletons, are non-unitary \cite{Siegel:1988gd,Metsaev:1995jp,Erdmenger:1997wy,Vasiliev:2009ck,Bekaert:2013zya,Metsaev:2016oic,Ponomarev:2021xdq}.

\begin{table}[htbp]
    \centering
    \caption{Unitary irreducible representations of  $\mathbb K$ with  ${\rm rank}f=1$ and $\bar\rho =0$.}
    \vspace{0.3cm}
    \label{table4}
    
    \begin{tabular}{ c c c}
        \toprule
       \textbf{UIR of $SL(2,\mathbb{R})$} & \textbf{Explicit realisation} & \textbf{Dimension} \\
        \midrule
            trivial &   (\ref{13nov1x1}), (\ref{13nov3}), (\ref{17nov2})   & GK dim $=1$   \\
     principal series &   (\ref{13nov1x1}), (\ref{13nov3}), (\ref{18nov1})   & GK dim $=2$  
             \\   
     other & by the same construction & GK dim $=2$
             \\
        \bottomrule
    \end{tabular}
\end{table}

Finally, it is interesting to note that the Casimir operator $C_6$ in (\ref{1nov4}) vanishes identically for representations with $\bar\rho=0$. Indeed, in this case $\Pi_{\alpha\dot\alpha}$ is realised with a factor of $\lambda_\alpha$, as can be seen from (\ref{13nov3}),
 \begin{equation}\label{21nov1x1}
dV_{\bar\rho,\lambda,\sigma}(\Pi_{\alpha\dot\alpha})=\lambda_\alpha \bar\pi_{\dot\alpha}.
\end{equation}
Similarly, $F_{\alpha\alpha}$ is realised with two factors of $\lambda_\alpha$. As a result, all contractions of undotted indices in
(\ref{1nov4}) vanish, so the Casimir operator $C_6$ is zero. Thus, although at fixed $f$ the $\bar\rho=0$ sector contains inequivalent representations, the only remaining Casimir operator $C_6$ cannot distinguish them. This scenario is similar to that of massless fields of definite helicity in four-dimensional Minkowski space. Fields of different helicities carry inequivalent representations, yet both Poincaré Casimir operators vanish in all of them.
In this case, helicity is defined as the constant of proportionality between the momentum and the Pauli-Lubański pseudovector. Similarly,
for null representations of the deformed chiral Poincaré algebra with $\bar\rho =0$, the generators $F_{\alpha\alpha}$ and $\Pi_{\alpha\dot\alpha}$ have a common factor of $\lambda$.
Removing this factor from $\Pi_{\alpha\dot\alpha}$ defines the operator $\bar\pi$, as in (\ref{21nov1x1}).
It can then be used to define the following invariant 
\begin{equation}\label{21nov1}
 C^0_6\equiv\left(\bar\pi_{\dot\alpha}\bar\pi_{\dot\alpha}+\frac \sigma 2\bar J_{\dot\alpha\dot\alpha}\right)^2.
\end{equation}
Evaluating this invariant in the representations with $\bar\rho=0$ given in (\ref{18nov1}), one can see that the $\bar\pi$ contributions cancel. This relates $C^0_6$ to the quadratic Casimir operator of $sl(2,\mathbb{R})$,
\begin{equation}\label{21nov2}
 C^0_6= -\left(\bar\kappa_{\dot\alpha}\frac{\partial}{\partial \bar\kappa^{\dot\alpha}}\right)^2 = \frac{1}{4} T_{ab}T^{ab} \equiv \frac{1}{2}C_2(sl(2,\mathbb{R})), \qquad T_{ab} \equiv dT(\bar{J}_{ab}).
\end{equation}

For convenience, we briefly summarise the results for representations with $\bar\rho=0$ in Table \ref{table4}.

\section{Conclusion}
\label{sec:8}

To improve our understanding of chiral higher-spin holography, in this paper we studied projective unitary irreducible representations of the deformed chiral Poincaré algebra in Klein signature. This algebra does not admit non-trivial central extensions, so the problem reduces to the analysis of ordinary unitary irreducible representations. To address this problem, we relied on the combination of the orbit method and the method of induced representations.
We first classified and explicitly constructed the unitary irreducible representations of its maximal nilpotent ideal. Then, focusing on a particular class of the associated coadjoint orbits, namely those corresponding to null field strengths, we classified and explicitly constructed the associated induced unitary irreducible representations of the deformed chiral Poincaré algebra.
Our results are briefly summarised in Tables \ref{table2}--\ref{table4}.

The deformed chiral Poincaré algebra can be regarded as a version of the Maxwell algebra in which the generator associated with the field strength is self-dual. Despite this close relation, it appears that the representation theories of these two algebras are very different. This difference can already be seen at the level of their Casimir operators.
Neither the Casimir operator associated with mass nor the Casimir operator associated with the Landau-level index of the Maxwell algebra has a counterpart in the deformed chiral Poincaré algebra, while the latter has a new Casimir operator of its own. Similarly, substantial differences in the structure of the representations of these algebras appear in the method of induced representations. In particular, unlike its counterpart in the usual Maxwell algebra, the stability subalgebra for a non-vanishing field strength in the deformed chiral Poincaré algebra may have a non-Abelian factor $sl(2,\mathbb{R})$. This accounts for the rich structure of the associated representations. In this context, the chiral singleton representation corresponds to the trivial representation of $sl(2,\mathbb{R})$, while the other unitary irreducible representations of $sl(2,\mathbb{R})$ lead to induced representations of the deformed chiral Poincaré algebra with larger Gel'fand-Kirillov dimensions. As a result, the chiral flat-space singleton representation appears to be the shortest unitary one, while the general structure of the representations has much in common with the structure of representations of the isometries of anti-de Sitter space.

There are a few natural extensions of our work that would be interesting to study in the future. Firstly, it would be important to analyse representations associated with the remaining orbits of the normal nilpotent subgroup, as these may be relevant to the description of other dual pairs. Secondly, it would be interesting to explore unitary irreducible representations of extensions of the deformed chiral Poincaré algebra by the remaining generators of the Lorentz algebra. Such an extension introduces a new Casimir operator associated with mass and therefore seems necessary if one wants to describe general field theories.

Besides that, we would like to develop field-theoretic realisations of the representations constructed here and to understand the related geometric aspects. Namely, it would be important to find the additional background structures that Minkowski space requires in order to accommodate these representations. One obvious candidate is a constant electromagnetic background with self-dual field strength. It seems that the desired effect can also be achieved by coupling to flat backgrounds of Maxwell gravity
\cite{deAzcarraga:2010sw}. See also \cite{Durka:2011nf,Hoseinzadeh:2014bla,Cebecioglu:2014rca,Aviles:2018jzw,Concha:2018zeb} for more recent work. Note also that for the self-dual Maxwell algebra, the connection that gauges the self-dual field strength arises naturally in the twistor literature and in various formulations of self-dual gravity \cite{Plebanski:1977zz,Hitchin:1980hp,Eastwood:1981jy,Woodhouse:1985id,Siegel:1992wd,Krasnov:2016emc,Krasnov:2021cva}. These fields have already appeared in the twistor-like description of chiral higher-spin theories \cite{Krasnov:2021nsq}.
Once these field-theoretic and geometric issues for general representations of the deformed chiral Poincaré algebra are clarified, it would be interesting to find a space suitable for a local field-theoretic description of the chiral flat-space singleton.

Finally, our more ambitious goal is to develop a parity-invariant completion of chiral higher-spin holography. This can provide an alternative holographic path towards the construction of parity-invariant higher-spin theories, whose direct construction has so far been prevented by locality obstructions.

\acknowledgments

The work of D. Ponomarev on sections 4--5 was supported by RSF grant 26-12-00240.

\appendix
\section{Conventions}\label{A}

In this appendix we review our conventions. 

We use the mostly-plus Minkowski metric $\eta_{\mu\nu}=\operatorname{diag}(-,+,+,+)$. For the totally antisymmetric tensor in four dimensions, we take $\epsilon^{0123}=-\epsilon_{0123}=1$.
Spinor indices are raised and lowered with
\begin{equation}\label{convention}
\epsilon^{\alpha\beta}=\epsilon^{\dot\alpha\dot\beta}=
\begin{pmatrix}
0 & \; 1 \\
-1 & \; 0
\end{pmatrix}
=-\epsilon_{\alpha\beta}=-\epsilon_{\dot\alpha\dot\beta}. 
\end{equation}
We use the following convention
\begin{equation}
\lambda^\alpha=\epsilon^{\alpha\beta}\lambda_\beta,
\qquad
\lambda_\alpha=\epsilon_{\alpha\beta}\lambda^\beta,
\end{equation}
and similarly for dotted indices. 
The standard rules of differentiation then entail
\begin{equation}\label{spinor-derivative-convention}
\frac{\partial}{\partial\bar\kappa_{\dot\alpha}}
=-\epsilon^{\dot\alpha\dot\beta}
\frac{\partial}{\partial\bar\kappa^{\dot\beta}},
\qquad
\frac{\partial}{\partial\bar\kappa^{\dot\alpha}}
=-\epsilon_{\dot\alpha\dot\beta}
\frac{\partial}{\partial\bar\kappa_{\dot\beta}}.
\end{equation}
The same convention is used for undotted spinor coordinates. 

We often use the same symbol to denote indices in which a tensor is symmetric. Moreover, if the expression is not already symmetric, repeated indices denote symmetrisation with unit weight. For example,
\begin{equation}
P_{\alpha\dot\alpha}S_{\alpha\dot\alpha}
\equiv\frac14\bigl(
P_{\alpha_1\dot\alpha_1}S_{\alpha_2\dot\alpha_2}
+P_{\alpha_2\dot\alpha_1}S_{\alpha_1\dot\alpha_2}
+P_{\alpha_1\dot\alpha_2}S_{\alpha_2\dot\alpha_1}
+P_{\alpha_2\dot\alpha_2}S_{\alpha_1\dot\alpha_1}
\bigr).  
\end{equation}

A Lorentz vector can be converted to a bispinor by
\begin{equation}\label{vector-bispinor}
v_{\alpha\dot\alpha}=v_\mu(\sigma^\mu)_{\alpha\dot\alpha},
\qquad v_\mu=-\frac12(\sigma_\mu)^{\dot\alpha\alpha} v_{\alpha\dot\alpha},
\end{equation}
where
\begin{equation}
\sigma^0=\begin{pmatrix}1&0\\ \;0&\;1\end{pmatrix},\qquad
\sigma^1=\begin{pmatrix}0&1\\\;1&\;0\end{pmatrix},\qquad
 \sigma^2=\begin{pmatrix}0&-i\\i&0\end{pmatrix},\qquad
\sigma^3=\begin{pmatrix}1&0\\0&-1\end{pmatrix}.
\end{equation}
Similarly, converting a rank-two tensor to spinor notation, one finds
\begin{equation}
F_{\alpha\dot\alpha,\beta\dot\beta}
:=F^{\mu\nu}(\sigma_\mu)_{\alpha\dot\alpha}
(\sigma_\nu)_{\beta\dot\beta}.
\end{equation}
If the initial tensor is antisymmetric, then its spinor form admits the decomposition
\begin{equation}\label{two-form-spinor}
F_{\alpha\dot\alpha,\beta\dot\beta}
=\epsilon_{\alpha\beta}\bar F_{\dot\alpha\dot\beta}
+\epsilon_{\dot\alpha\dot\beta}F_{\alpha\beta}, \qquad
F_{\alpha\beta}=F_{\beta\alpha}, \quad
\bar F_{\dot\alpha\dot\beta}=\bar F_{\dot\beta\dot\alpha}.
\end{equation}
In this decomposition, $F$ and $\bar{F}$ correspond to the self-dual and anti-self-dual parts of $F^{\mu\nu}$, respectively.

 We also use the abbreviations
\begin{equation}
F^2 \equiv F_{\alpha\beta}F^{\alpha\beta},
 \qquad
\Pi^2\equiv \Pi_{\alpha\dot\alpha}\Pi^{\alpha\dot\alpha},
 \qquad
 \bar J^2\equiv \bar J_{\dot\alpha\dot\beta}
 \bar J^{\dot\alpha\dot\beta}.
\end{equation}

\section{\texorpdfstring{Derivation of $C_6$}{Derivation of C6}}
\label{B}
In this appendix we derive expression \eqref{1nov4} for the quartic Casimir operator $C_6$ of the deformed chiral Poincaré algebra and of the self-dual Maxwell algebra.

We start by considering the general quartic ansatz for a new Casimir operator
\begin{equation}\label{ansatz}
x_1F^2\bar J^2 +x_2F^{\alpha\beta} \Pi_{\alpha\dot\alpha}\Pi_{\beta\dot\beta}\bar J^{\dot\alpha\dot\beta} +x_3(\Pi^2)^2.
\end{equation}
Commutation with $F$ is automatic, while invariance under $J$ and $\bar J$ follows from the complete index contractions. It remains to 
require (\ref{ansatz}) to commute with $\Pi_{\gamma\dot\gamma}$. Using the commutation relations
\begin{equation}
[\bar J_{\dot\alpha\dot\beta},\Pi_{\gamma\dot\gamma}]=i\left(
\epsilon_{\dot\gamma\dot\alpha}\Pi_{\gamma\dot\beta}
+\epsilon_{\dot\gamma\dot\beta}\Pi_{\gamma\dot\alpha}
\right),\qquad
[\Pi_{\alpha\dot\alpha},\Pi_{\beta\dot\beta}]=i\epsilon_{\dot\alpha\dot\beta}F_{\alpha\beta},
\end{equation}
together with the identity $F^{\alpha\beta}F_{\alpha\gamma}=\frac12F^2\delta^\beta{}_\gamma$, we find the following expression for the commutator of (\ref{ansatz}) with the deformed translations
\begin{equation}
\label{4dec1}
\begin{aligned}
  &\left[ x_1F^2\bar J^2+x_2 F^{\alpha\beta}\Pi_{\alpha\dot\alpha}\Pi_{\beta\dot\beta}\bar J^{\dot\alpha\dot\beta}+x_3 (\Pi^2)^2, \Pi_{\gamma\dot\gamma}\right]\\
& \qquad =x_1 F^2\left(-4i\Pi_\gamma{}^{\dot\alpha}\bar J_{\dot\alpha\dot\gamma}
+6\Pi_{\gamma\dot\gamma}\right)+2ix_3\left(\Pi^2F_\gamma{}^\alpha \Pi_{\alpha\dot\gamma}+F_\gamma{}^\alpha \Pi_{\alpha\dot\gamma}\Pi^2
\right)\\
& \qquad \qquad \qquad  +x_2\left(iF^2\Pi_\gamma{}^{\dot\alpha}\bar J_{\dot\alpha\dot\gamma}-iF^{\alpha\beta}\big(\Pi_{\alpha\dot\gamma}\Pi_{\beta\dot\beta}
\Pi_\gamma{}^{\dot\beta}+\Pi_{\alpha\dot\alpha}\Pi_{\beta\dot\gamma}
\Pi_\gamma{}^{\dot\alpha}\big)\right).  
\end{aligned}
\end{equation}

Using the commutator of the deformed translations, we can rearrange the terms in the last line of (\ref{4dec1}) as
\begin{align}
&F^{\alpha\beta}\left(\Pi_{\alpha\dot\gamma}\Pi_{\beta\dot\beta}
\Pi_\gamma{}^{\dot\beta}+\Pi_{\alpha\dot\alpha}\Pi_{\beta\dot\gamma}
\Pi_\gamma{}^{\dot\alpha}\right)=\frac12\left(\Pi^2F_\gamma{}^\alpha \Pi_{\alpha\dot\gamma}+F_\gamma{}^\alpha \Pi_{\alpha\dot\gamma}\Pi^2\right)-\frac{3i}{2}F^2\Pi_{\gamma\dot\gamma}.
\end{align}
Consequently, the right-hand side of (\ref{4dec1}) reduces to
\begin{equation}
\label{4dec2}
\begin{aligned}
  &i(x_2-4x_1)F^2\Pi_\gamma{}^{\dot\alpha}\bar J_{\dot\alpha\dot\gamma}
+\left(6x_1-\frac32 x_2\right)F^2\Pi_{\gamma\dot\gamma}\\
&\qquad \qquad +i\left(2x_3-\frac{x_2}{2}\right)\left(\Pi^2F_\gamma{}^\alpha \Pi_{\alpha\dot\gamma}
+F_\gamma{}^\alpha \Pi_{\alpha\dot\gamma}\Pi^2\right).  
\end{aligned}
\end{equation}
It is not hard to see that all three terms in (\ref{4dec2}) are linearly independent. Therefore, for (\ref{ansatz}) to define a Casimir operator, it is necessary and sufficient to impose
\begin{equation}
x_1=\frac{1}{4}x_2,\qquad x_2=4x_3.
\end{equation}
Choosing the overall normalisation $x_3=\frac14$ gives
\begin{equation}
x_1=\frac{	1}{4},\qquad x_2=1,
\end{equation}
which reproduces the Casimir operator \eqref{1nov4}.

\section{Technical lemma}\label{C}

In this appendix we review a Lie algebra version of Theorem 8.3 from \cite{Mackey1958Extensions}.

Suppose we have a group $\mathcal N\rtimes \mathcal G $ and
let $\mathbb X$, $\mathbb G$ and $\mathbb L$ denote the Lie algebras of $\mathcal N$, $\mathcal G$ and $\mathcal N\rtimes \mathcal G $, respectively. Moreover,
let us assume that we know a unitary irreducible representation $dR$ of $\mathbb L$,
\begin{equation}
\label{14nov6}
\begin{split}
dR: &\quad X \to dV(X), \quad X \in \mathbb X,\\
dR: &\quad G \to S(G), \quad G \in \mathbb G,
\end{split}
\end{equation}
whose restriction to $\mathbb X$ is irreducible. Our goal is to construct all the unitary irreducible representations $d\tilde{R}$ of $\mathbb L$ whose restrictions to $\mathbb X$ are direct sums of copies of $dV$, that is,
\begin{equation}
\label{14nov7}
d\tilde{R}(X) = dV(X) \otimes I_H, \qquad X \in \mathbb X
\end{equation}
with $ I_H$ denoting the identity operator on some additional Hilbert space $H$.

Since $\mathcal N$ is a normal subgroup of $\mathcal N\rtimes \mathcal G $, 
\begin{equation}
\label{14nov8}
[G,X] = X' \in \mathbb X, \qquad \forall X\in \mathbb X, \quad \forall G\in \mathbb G.
\end{equation}
For the representation $d\tilde{R}$, this entails
\begin{equation}
\label{14nov9}
[d\tilde{R}(G),dV(X)\otimes I_H] = dV(X')\otimes I.
\end{equation}
In turn, for $dR$ one has
\begin{equation}
\label{14nov10}
[S(G),dV(X)] = dV(X')
\end{equation}
and 
\begin{equation}
\label{14nov11}
[S(G)\otimes I_H,dV(X)\otimes I_H] = dV(X')\otimes I_H
\end{equation}
as a consequence.
Subtracting (\ref{14nov11}) from (\ref{14nov9}), we find
\begin{equation}
\label{14nov12}
[d\tilde{R}(G) - S(G)\otimes I_H,dV(X)\otimes I_H] = 0.
\end{equation}
Since the operators $dV(X)$ act irreducibly, Schur's lemma gives
\begin{equation}
\label{14nov13}
d\tilde{R}(G) - S(G)\otimes I_H = I_{dR} \otimes T(G),
\end{equation}
where $ I_{dR}$ is the identity operator on the representation space of $dR$ and $T(G)$ is some operator on $H$.

Therefore, any representation $d\tilde{R}(G)$ satisfying (\ref{14nov7}) should be of the form
\begin{equation}
\label{14nov14}
d\tilde{R}(G)   =S(G)\otimes I_H + I_{dR} \otimes T(G).
\end{equation}
Checking the commutation relations of $\mathbb G$, one finds that the operators $T(G)$ form a representation of this algebra.
Furthermore, irreducibility and unitarity of the full representation $d\tilde{R}$ are together equivalent to irreducibility and unitarity of $T$.
Thus, the problem of classifying suitable representations $d\tilde{R}$ reduces to the classification of unitary irreducible representations of $\mathbb G$.

\bibliographystyle{JHEP}
\bibliography{biblio.bib}

\end{document}